\documentclass[sigconf,screen]{acmart}

\copyrightyear{2027}
\acmYear{2027}
\setcopyright{cc}
\setcctype{by}
\acmConference[CHI '27]{Proceedings of the 2027 CHI Conference on Human Factors in Computing Systems}{May 10--14, 2027}{Pittsburgh, PA, USA}
\acmBooktitle{Proceedings of the 2027 CHI Conference on Human Factors in Computing Systems (CHI '27), May 10--14, 2027, Pittsburgh, PA, USA}
\acmDOI{10.1145/3856830.3876987}
\acmISBN{979-8-4007-3071-9/2027/05}

\usepackage{algorithm2e}
\usepackage{enumitem}
\newlength{\questionWidth}

\begin{document}

\renewcommand{\algorithmautorefname}{Algorithm}
\renewcommand{\subsectionautorefname}{Section}
\renewcommand{\appendixautorefname}{Appendix}

\title{When Should AI Join In? Structuring and Pacing AI Agent Participation in Virtual Meetings}

\author{Longfei Chen}
\authornote{This work was primarily conducted during an internship at Microsoft Research Asia.}
\orcid{0009-0002-4596-8093}
\affiliation{%
  \institution{School of Information Science and Technology, ShanghaiTech University}
  \city{Shanghai}
  \country{China}
}
\email{chenlf@shanghaitech.edu.cn}

\author{Yun Wang}
\authornotemark[2]
\orcid{0000-0003-0468-4043}
\affiliation{
  \institution{Microsoft Research Asia}
  \city{Hong Kong}
  \country{China}
}
\email{wangyun@microsoft.com}

\author{Liwenhan Xie}
\orcid{0000-0002-2601-6313}
\affiliation{
  \institution{School of Computing, National University of Singapore}
  \city{Singapore}
  \country{Singapore}
}
\email{liwenhan.xie@nus.edu.sg}

\author{Sean Rintel}
\orcid{0000-0003-0840-0546}
\affiliation{
  \institution{Microsoft Research}
  \city{Cambridge}
  \country{United Kingdom}
}
\email{serintel@microsoft.com}

\author{Yan Lu}
\orcid{0000-0001-5383-6424}
\affiliation{
  \institution{Microsoft Research Asia}
  \city{Beijing}
  \country{China}
}
\email{yanlu@microsoft.com}

\author{Quan Li}
\authornote{Corresponding authors.}
\orcid{0000-0003-2249-0728}
\affiliation{
  \institution{School of Information Science and Technology, ShanghaiTech University}
  \city{Shanghai}
  \country{China}
}
\email{liquan@shanghaitech.edu.cn}

\begin{abstract}
  As AI takes active roles in collaboration, a key challenge is structuring its participation and pacing its actions. In virtual meetings, agent interventions enter an ongoing, real-time process of shared attention, turn-taking, and coordination. Informed by a formative study ($N=12$), we propose a behavioral framework that organizes agent responsibilities around four coordination goals and uses a \textit{plan-and-pace} loop to separate proposing actions from deciding whether to execute, defer, merge, or drop them. We instantiate this framework in \textit{Chorus}, a meeting system with four role-specialized agents and a shared workspace. In Study 1 ($N=12$), participants reported clearer responsibility boundaries and action purposes with \textit{Chorus} than with a single generalist agent. Coding analysis in Study 2 ($N=9$) indicated that interventions under \textit{With-Pacing} were more often judged relevant to the discussion and appropriately timed than under \textit{Without-Pacing}. These findings inform the design of legible responsibilities and context-sensitive action regulation for proactive AI meeting agents.
\end{abstract}



\begin{teaserfigure}
 \includegraphics[width=\textwidth]{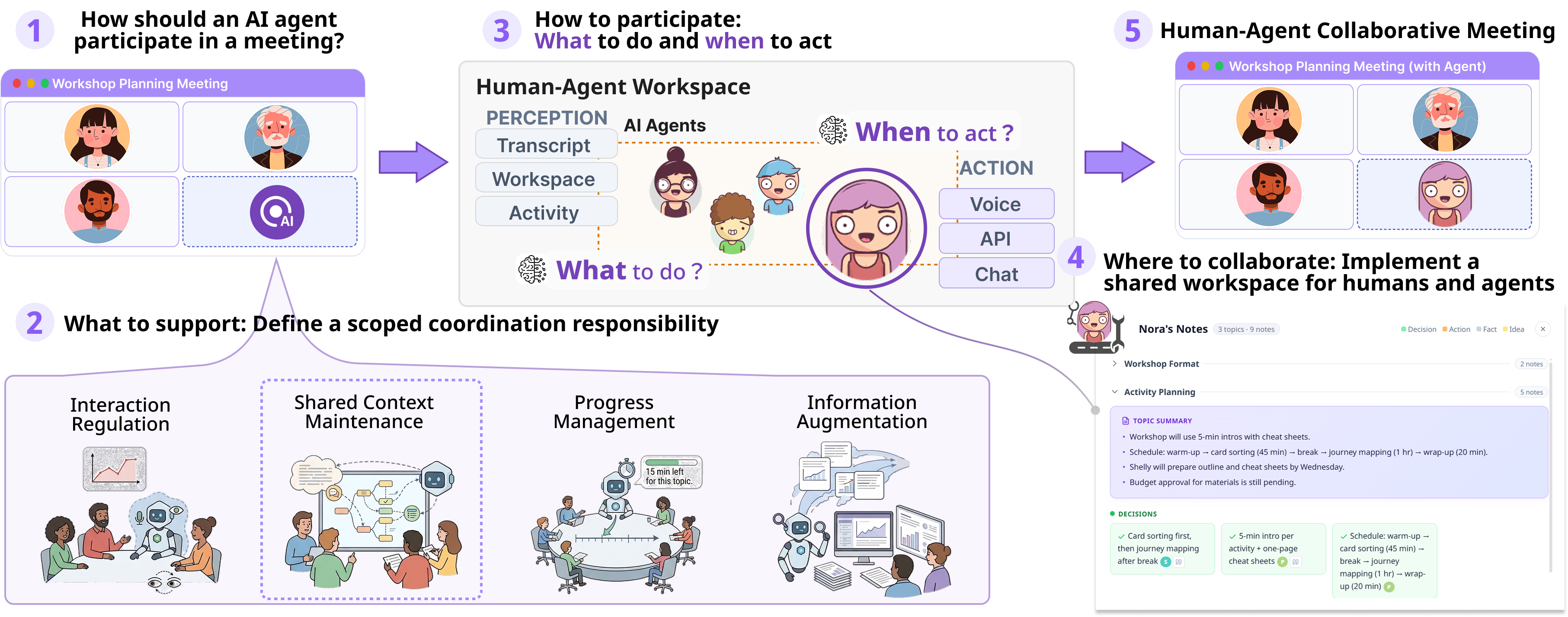}
  \caption{Starting from the question of (1) how AI agents should participate in a virtual meeting, we (2) organize agent responsibilities around scoped coordination goals and (3) use \textit{plan-and-pace} to separate candidate-action formation from decisions about whether and when those actions should enter the meeting as its state evolves. By instantiating this framework in (4) a system comprising role-specialized agents and a shared workspace, we explore (5) legible agent participation in virtual meetings.}
  \Description{The diagram moves from a meeting with a generic AI participant to one with a role-specialized agent. Four illustrated responsibilities sit below the meeting: interaction regulation, shared context maintenance, progress management, and information augmentation. Shared context maintenance is highlighted and linked to Nora's notes, which show a topic summary and decision cards. The center panel connects transcript, workspace, and activity inputs to decisions about what to do and when to act, with voice, API, and chat shown as outputs.}
  \label{fig:framework-overview}
\end{teaserfigure}

\maketitle

\section{Introduction}
\par Virtual meetings are pivotal to collaborative work, supporting ideation, planning, and collective decision-making. These activities unfold in real time through speech, chat, and shared workspaces~\cite{pongolini2011global,sarkar2021promise}. Beyond contributing ideas, participants must navigate turn-taking, track the accumulation of information, and sustain common ground throughout the discussion~\cite{clark1991grounding,dourish1992awareness}. In this environment, actions are inherently interdependent: a single contribution can reshape the informational context, redirect collective attention, and influence who speaks next, while the overall trajectory of the conversation emergently develops through a series of reciprocal responses. Therefore, virtual meetings function as both a medium for information exchange and a process of synchronous coordination, wherein participants continuously calibrate their behavior as the interaction dynamically unfolds.

\par Computational meeting support has evolved from capturing meeting content to structuring and interpreting it. Early systems used audio recording and speech recognition to preserve ephemeral discussion~\cite{hindus1992ubiquitous,renals2007recognition}. Later systems transformed live conversations into browsable structures and visual representations~\cite{chandrasegaran2019talktraces,chen2023meetscript}. Generative AI now enables meeting summarization, action-item extraction, and open-ended question answering~\cite{asthana2025summaries,microsoft_copilot,zoom_ai}. Most current systems present captured or AI-generated content as supplementary artifacts beside the meeting interface, leaving participants to decide whether and how to use them. Emerging systems go further by recommending relevant materials~\cite{xia2023crosstalk,liu2023visual} or adapting layouts based on meeting dynamics~\cite{park2024coexplorer}. Although these approaches give AI partial control over what to present and when, integrating such suggestions into group discussion remains a human choice, as the system's role is still limited to side panels, visual cues, or interface adjustments.

\par As AI enters live meeting interaction, its actions occupy collective attention and compete for speaking opportunities. Recent work has explored AI agents that help participants reflect on meeting goals~\cite{chen2025we}, promote inclusive participation~\cite{houtti2025observe}, and even join group discussions as active contributors~\cite{houde2025controlling,bai2025can}. We define this mode of operation as \textit{proactive participation}, situations in which the AI initiates interventions based on real-time contextual understanding, rather than in response to explicit user requests. Such proactive behavior holds promise for introducing novel perspectives and facilitating coordination; however, it also carries inherent risks of disrupting human interaction, by interrupting a participant's ongoing thought process~\cite{mcfarlane2002scope,bailey2006need} or preempting a turn that another participant was about to take~\cite{sacks1974simplest,skantze2021turn}.

\par To examine how people perceive and respond to proactive AI participation in virtual meetings, we conducted a Wizard-of-Oz (WoZ) formative study with 12 participants. Participants recognized the coordination benefits of summaries, progress reminders, reflective questions, and participation regulation. Yet when a single AI assistant delivered all these functions, some participants struggled to form stable expectations about its responsibilities and capabilities. We also found that AI-initiated interventions could disrupt ongoing interaction if they occurred while participants were still actively exchanging ideas, even when the content was task-relevant. Moreover, some candidate interventions prepared by the assistant became obsolete before they could be delivered, as participants had already resolved the underlying issue, shifted to a new topic, or received equivalent support through other means. These findings led to three design considerations: (1) organize heterogeneous forms of AI support around distinct and recognizable responsibilities; (2) decouple the generation of a candidate AI action from the decision of when to introduce it into the shared conversation; and (3) continuously re-evaluate each pending candidate action to determine whether to execute it, defer it further, merge it with others, or drop it altogether.

\par Drawing on these findings, we propose an agent behavior framework for proactive AI support in virtual meetings that couples responsibility organization with action regulation. The framework structures responsibilities around four non-exhaustive meeting-coordination goals: \textit{progress management}, which advances the agenda and manages time; \textit{shared context maintenance}, which captures ideas, decisions, and open issues; \textit{interaction regulation}, which intervenes in stalled discussions and draws attention to overlooked contributions; and \textit{information augmentation}, which supplies relevant information in response to emerging knowledge needs. Central to the framework is a \textit{plan-and-pace} mechanism that decouples action generation from action timing. In the \textit{planning} phase, the agent generates a candidate action based on its goal and the current meeting state, then enqueues it as a revocable proposal in a waiting set; the \textit{pacing} phase then assesses whether and when to introduce that proposal into the live meeting, deciding to execute, defer, merge, or drop it.

\par We instantiate this framework in a system called \textit{Chorus}, which features four visible, role-specialized agents---\textit{Tao}, \textit{Nora}, \textit{Iris}, and \textit{Scout}---each assuming one of the above responsibilities. These agents provide support through their own worksites within a shared workspace and also participate via the meeting's voice channel. We conducted two user studies guided by the following research questions:
\begin{itemize}[nosep]
    \item \textbf{RQ1:} How do participants understand and experience proactive meeting support when its responsibilities are distributed across role-specialized agents versus consolidated in a single generalist agent?
    \item \textbf{RQ2:} How does the \textit{plan-and-pace} mechanism regulate whether and when candidate actions enter an ongoing meeting, and what benefits and costs do participants experience?
\end{itemize}

\par \textbf{Study 1} ($N=12$) addresses \textbf{RQ1} by comparing support distributed across role-specialized agents with the same capabilities consolidated in a single generalist agent, examining how participants understand and experience these configurations. \textbf{Study 2} ($N=9$) addresses \textbf{RQ2} by comparing \textit{With-} and \textit{Without-Pacing} while keeping planning unchanged, examining how pacing shapes whether and when candidate actions enter the meeting and the benefits and costs participants experience. The two user studies and the formative study involved separate groups of participants, with 33 unique participants across the three studies. These studies highlight the benefits and trade-offs of responsibility organization and action regulation in proactive meeting support. Overall, our work makes three contributions:

\begin{itemize}[nosep]
    \item An agent behavior framework for proactive AI participation in virtual meetings that organizes responsibilities around recognizable roles to help participants interpret why an agent intervenes, and regulates whether and when proposed actions enter the meeting.
    \item A system instantiation, \textit{Chorus}, comprising four role-specialized agents and shared infrastructure, which demonstrates how proactive participation can be made understandable and regulatable in virtual meetings.
    \item Two user studies examining perceived responsibility understanding across role-specialized and generalist configurations, and participant experience with and without pacing.
\end{itemize}

\section{Related Work}

\subsection{Meeting Support: From Information Processing to Proactive Participation}
\par Computational systems have long helped participants capture, revisit, and collectively construct a shared understanding of ongoing meetings. \textit{TalkTraces}~\cite{chandrasegaran2019talktraces} transforms live speech into a browsable, multi-view visualization that supports awareness and retrospective analysis of the discussion. Real-time transcripts, summaries, and keyword highlights help temporarily disengaged participants regain context and rejoin the conversation~\cite{son2023okay,lee2025since}. Other systems organize meeting information into collaborative, manipulable spaces: \textit{MeetScript}~\cite{chen2023meetscript} supports annotation over a live transcript, while \textit{MeetMap}~\cite{chen2025meetmap} maps discussion onto an editable conversation graph. Despite varying automation, these outputs remain informational artifacts that participants must interpret and choose whether to inspect, edit, and reintegrate into spoken dialogue. This emphasis on perceptible artifacts aligns with \textit{workspace awareness}~\cite{dourish1992awareness}, which helps collaborators understand ongoing activities and how changes relate to their work.

\par Building on this tradition, some recent systems give AI a greater role in determining what support to offer and when. \textit{CrossTalk}~\cite{xia2023crosstalk} recommends content or operations based on conversational intent; \textit{Visual Captions}~\cite{liu2023visual} generates visual representations from live speech; and \textit{CoExplorer}~\cite{park2024coexplorer} adapts tools and layouts to shifting meeting dynamics. However, their interventions remain confined to panels, visual elements, or configuration changes. Participants may inspect, modify, or ignore them, and these systems do not claim a speaking turn in the shared conversation. Other systems participate directly in group discussions by prompting teams to reflect on their goals~\cite{chen2025we}, reminding participants about the agenda or remaining time~\cite{microsoft_facilitator}, or regulating participation opportunities~\cite{houtti2025observe}. Beyond these facilitation functions, systems also enable agents to contribute ideas and perspectives to the discussion itself. \textit{Koala}~\cite{houde2025controlling} supports brainstorming in \textit{Slack} by generating ideas and evaluating whether to share them with the group. \textit{SEAM}~\cite{bai2025can} uses embodied stand-ins powered by large language models (LLMs) to proactively contribute absent members' perspectives to asynchronous meetings based on their interests and agenda notes. By participating directly in the discussion, however, agents may compete with human participants for shared attention and opportunities to contribute. Prior studies show that participants resist agents that dominate the conversation and want control over when and how agents intervene~\cite{houtti2025observe,houde2025controlling}.

\par Collectively, these efforts mark a shift from treating AI as a peripheral informational resource to positioning its actions within real-time meeting coordination. Once AI enters the shared interaction, participants must understand its participatory behavior, while the system must continually align its actions with unfolding human activity. Therefore, we treat AI participation itself as a design object: we organize heterogeneous meeting support into recognizable responsibilities and continually regulate candidate actions as the interaction evolves over time.

\subsection{AI Participation in Team Collaboration}
\par Positioning AI as a collaborative team member situates its substantive contributions and behavioral patterns within the team's division of labor and coordination processes. The \textit{machines-as-teammates} agenda~\cite{seeber2020machines} conceptualizes AI as a team member with autonomy and interdependence, potentially strengthening collaborative performance while reshaping team relationships and work practices. Research on shared mental models further suggests that members must understand one another's capabilities, goals, and responsibilities to anticipate teammates' behavior and coordinate effectively~\cite{andrews2023role}. Extending this perspective to human--AI teams similarly requires appropriate expectations of an AI teammate.

\par HCI research has explored this collaborative potential across a range of tasks. In human--AI ideation, hybrid groups can mitigate conventional brainstorming's production losses~\cite{bouschery2023ai}, while LLMs support both idea generation and selection in structured brainwriting~\cite{shaer2024ai}. In group decision-making, an LLM-powered devil's advocate can prompt teams to scrutinize AI recommendations more carefully~\cite{chiang2024enhancing}. In collaborative content production, AI teammates can reshape communication patterns and labor division while improving some output measures~\cite{ju2025collaborating}. Multi-agent ideation systems also use differentiated personas and inter-agent discussion to enhance social presence and support idea elaboration~\cite{quan2025towards}. Across these tasks, however, task designs and interfaces typically assign AI actions to predefined positions, such as fixed rounds, decision stages, shared-workspace workflows, or structured ideation steps. These arrangements facilitate coordination with AI participation but largely constrain its initiative to explicit requests, fixed turns, or predetermined task stages.

\par By contrast, \textit{proactive participation} grants AI a degree of initiative: \textit{the system observes ongoing team activity and introduces reminders, questions, counterarguments, or suggestions without awaiting an explicit request.} Empirical research shows that such participation can benefit team processes while creating collaborative tensions. In temporary online design teams, proactive voice interventions reduced unidirectional exchanges and perceived relationship conflict~\cite{chen2025balanced}. In power-imbalanced group decision-making, a conversational agent that proactively raised counterarguments encouraged minority opinion expression and increased satisfaction with both the process and outcome~\cite{lee2025catalysts}. Yet participants in group ideation valued an agent's contributions while resenting its dominance and wanting control over when, where, and how it responded~\cite{houde2025controlling}. In time-sensitive collaborative problem-solving, a proactive peer sometimes provided timely hints and memory support but could disrupt workflow, increase workload, and foster overreliance; a facilitator that intervened more conservatively had limited effects on task outcomes~\cite{mukhopadhyay2026exploring}. Research on synchronous collaboration further shows that teams' willingness to include AI depends on its fit with individual, team, and organizational contexts, as well as its representation, social prominence, and engagement~\cite{johnson2025synchronous}. Proactive participation thus becomes a team-level coordination arrangement: it redistributes who can initiate action, claim shared attention, and constrain that influence. Its design must account for the role an agent assumes, the team state informing its interventions, and how participants understand and control its actions. We focus on synchronous virtual meetings as a representative setting where ideation, planning, and collective decision-making require participants to coordinate in real time~\cite{a2014understanding,pongolini2011global}. Such meetings provide a focused setting for examining the shift from on-demand support to proactive participation as part of a team.

\subsection{Timing and Continuous Regulation of Proactive AI Actions}
\par When AI proactively supports a shared conversation, it must weigh a candidate action's potential benefit against the contextual cost of inserting it into ongoing interaction. Mixed-initiative research argues that systems should consider a user's activity and context when deciding whether and when to provide support~\cite{horvitz1999principles,allen2001architecture,horvitz2007reflections}. Interruption research further shows that timing changes the cognitive and emotional costs of identical support; task boundaries tend to be less disruptive than active task execution~\cite{mcfarlane2002scope,bailey2006need}. In multi-party conversation, turn organization further constrains appropriate intervention opportunities. Conversation analysis shows that turn boundaries are managed locally and collaboratively by participants~\cite{sacks1974simplest}, and transitions may depend on semantic, syntactic, prosodic, and gaze cues. A brief silence can occur either within a speaker's turn or at a point where another participant can take the floor~\cite{skantze2021turn}. Therefore, even when AI has identified what support it could provide, whether it is appropriate to intervene depends on the state of the ongoing interaction.

\par Recent HCI research has explored how cues from ongoing activity and conversation can inform decisions about whether and when AI should intervene. Chen et al.~\cite{chen2025needhelp} developed a programming assistant that generates proactive suggestions from workspace states and uses editor events to decide when to display them. In text conversations, \textit{Inner Thoughts}~\cite{liu2025proactive} separates generating candidate thoughts from deciding whether to speak, retrieves earlier thoughts, and allows them to evolve with the conversation while evaluating whether to express them based on intrinsic motivation. Our work similarly decouples candidate formation from intervention timing, but addresses a different coordination setting: supporting synchronous virtual meetings through role-specialized agents with heterogeneous capabilities (e.g., note-taking, time management, and information retrieval). Because these agents act across both silent workspace updates and floor-claiming voice channels, our framework pairs scoped responsibilities with explicit action lifecycle management---continually re-evaluating pending actions to determine whether to execute, defer, merge, or drop them as the meeting evolves---and exposes lightweight visual cues of agents' runtime states so participants can anticipate and co-regulate interventions.

\section{Formative Study}
\par We conducted a WoZ~\cite{dahlback1993wizard,maulsby1993prototyping} study to examine how participants interpreted proactive meeting support and how intervention timing shaped ongoing multi-party interaction.

\subsection{Participants}
\par We recruited 12 university participants (\textbf{P1}--\textbf{P12}; 5 females, 7 males; ages 21--30) and assigned them to four triads. All attended at least one online meeting weekly and had virtual collaboration experience; nine had used AI-enabled meeting tools. Participants consented to recording and received a gift card worth approximately \$10.

\subsection{Procedure}
\par Each group held a 30-minute \textit{Microsoft Teams} meeting to plan an academic discussion event, including its theme, speakers, format, and initial program. The open-ended task required participants to coordinate preferences, manage time, and reach consensus on a shared proposal.

\par After a background questionnaire and task briefing, participants were told that an AI assistant could proactively speak or post in chat and could receive chat requests. They knew it might summarize, remind, or ask questions, but not its triggering rules. Afterward, each participant completed a semi-structured interview about helpful and disruptive behaviors, perceived responsibilities, and control preferences, followed by disclosure of the Wizard operation.

\begin{figure}[htbp]
    \centering
    \includegraphics[width=\linewidth]{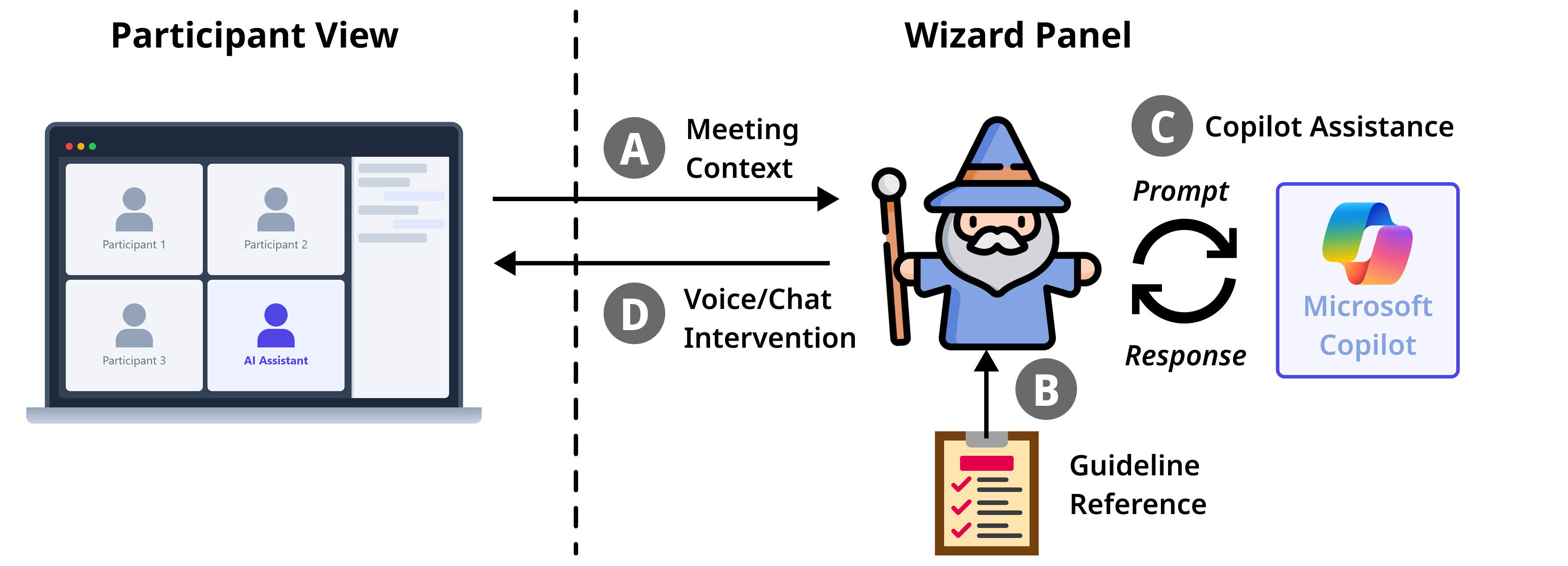}
    \caption{Wizard-of-Oz setup. Participants saw a consistent general-purpose AI assistant in Microsoft Teams. The Wizard (A) monitored the meeting context, (B) consulted the intervention guidelines, (C) used Copilot only to support situational understanding, and (D) delivered interventions through synthesized speech or chat.}
    \Description{A dashed line separates the participant view on the left from the hidden Wizard panel on the right. The participant view shows three participant tiles, one AI Assistant tile, and a chat pane. One arrow carries meeting context to the Wizard, and another carries voice or chat interventions back to the participant view. The guideline reference and the prompt-and-response exchange with Copilot are both on the Wizard side.}
    \label{fig:woz-setup}
\end{figure}

\subsection{Wizard Setup and Intervention Protocol}
\par The same researcher served as Wizard in all sessions after two excluded pilots. As shown in \autoref{fig:woz-setup}, participants saw their triad and a consistently named and represented assistant in \textit{Microsoft Teams}, while the Wizard used a hidden control panel. The Wizard followed four cue-based intervention rules while retaining control over each action's content, timing, and delivery. \autoref{app:woz-protocol} details this workflow and the complete rules (\autoref{tab:woz-rules}). Candidate actions were normally delivered at topic or turn transitions. To probe timing, the Wizard delivered two to four semantically relevant actions per session during active exchanges. Logs recorded each candidate's formulation time, type, and final delivery or withdrawal.

\subsection{Data Collection and Analysis}
\par We collected audio, video, chat, Wizard notes, and interviews, correcting automatically generated transcripts against the recordings. The Wizard delivered 52 interventions (10--15 per triad; $M=13$): 41 at regular opportunities and 11 deliberately mistimed probes (\autoref{tab:woz-counts}).

\begin{table}[htbp]
    \centering
    \caption{Interventions delivered in each formative-study meeting. Parentheses indicate deliberately ill-timed probes.}
    \label{tab:woz-counts}
    \Description{The table reports interventions delivered to four groups in the formative study. Across the four meetings, the Wizard delivered 52 interventions, including 11 deliberately ill-timed probes. The interventions comprised 20 discussion summaries, 11 progress reminders, 15 reflective questions, and 6 participation regulation actions. Individual groups received between 10 and 15 interventions.}
    \footnotesize
    \setlength{\tabcolsep}{2.5pt}
    \begin{tabular}{@{}lccccc@{}}
        \toprule
        \textbf{Group} &
        \shortstack{\textbf{Delivered}\\\textbf{Interventions}} &
        \shortstack{\textbf{Discussion}\\\textbf{Summary}} &
        \shortstack{\textbf{Progress}\\\textbf{Reminder}} &
        \shortstack{\textbf{Reflective}\\\textbf{Question}} &
        \shortstack{\textbf{Participation}\\\textbf{Regulation}} \\
        \midrule
        G1 & 13 (4) & 5 & 2 & 6 & 0 \\
        G2 & 10 (2) & 3 & 2 & 3 & 2 \\
        G3 & 14 (2) & 7 & 4 & 2 & 1 \\
        G4 & 15 (3) & 5 & 3 & 4 & 3 \\
        \midrule
        Total & 52 (11) & 20 & 11 & 15 & 6 \\
        \bottomrule
    \end{tabular}
\end{table}

\par We conducted collaborative reflexive thematic analysis~\cite{clarke2017thematic}. Two researchers independently open-coded the meeting and interview data, compared interpretations and negative cases, and iteratively developed themes across groups and intervention types. They also independently annotated all 52 interventions for type, channel, cue, probe status, and four nonexclusive responses: explicit acknowledgment, uptake in subsequent discussion, ignore, and interactional disruption/repair. Disagreements were resolved through discussion.

\subsection{Key Findings}
\par \textbf{F1: Participants perceived coordinative value in different forms of proactive support.} All participants identified at least one valuable form of support; 38 of 52 interventions received an explicit response and 30 entered subsequent discussion. Participants said summaries helped them recall and build on prior discussion, time reminders helped ``\textit{adjust the pace of the meeting}'' (\textbf{P1}, \textbf{P6}), and speaking invitations ``\textit{helped quieter members join}'' (\textbf{P9}).

\par \textbf{F2: Expectations of responsibility were unstable under a single AI identity.} Eight participants reported difficulty summarizing the assistant's responsibilities, and six said they could not reliably anticipate when or why it would intervene. \textbf{P10} explained, ``\textit{It seemed to do a little of everything, but I couldn't tell what it was mainly responsible for.}'' These accounts suggest that participants found it difficult to relate the varied support offered under this single identity to stable expectations of responsibility.

\par \textbf{F3: Content-relevant actions had different effects depending on timing.} Eleven participants said helpfulness depended on when an intervention occurred. Of 41 regularly timed actions, 34 were acknowledged, 28 taken up, 5 ignored, and 3 caused disruption or repair. Of 11 ill-timed probes, only 4 were acknowledged and 2 taken up, while 6 were ignored and 8 disrupted interaction; nine participants described at least one probe as disruptive. Thus, relevant content still imposed costs when it competed with an ongoing exchange.

\par \textbf{F4: Candidate actions changed in relevance and necessity while waiting.} Of 68 logged candidates, 52 were delivered and 16 withdrawn: seven because participants resolved the issue, five because the topic changed, and four because equivalent support had already appeared. Waiting therefore changed not only when an action could execute but also whether it should enter the meeting at all.

\subsection{Design Considerations}
\par \textbf{DC1: Organize heterogeneous support around stable, recognizable responsibilities.} \textbf{F1} shows that participants may recognize and use different forms of support, including summaries, progress reminders, reflective questions, and participation regulation. \textbf{F2}, however, shows that under the general-purpose assistant configuration used in our study, participants could struggle to understand why the AI intervened and what it might do next. Systems should therefore organize heterogeneous support into responsibilities with clear boundaries, and make the coordination goal and action scope associated with each responsibility consistent and visible. Doing so can help participants relate a specific action to a relatively stable expectation of responsibility. Prior work likewise suggests that clear descriptions of AI behavior and shared mental models can help calibrate expectations in human--AI collaboration~\cite{andrews2023role,cabrera2023improving}.

\par \textbf{DC2: Separate the formation of a candidate action from the timing of its entry into shared interaction.} \textbf{F3} shows that content relevance alone does not make an action appropriate for immediate delivery. When an action competes with an ongoing exchange, it may still cause a pause, overlap, or turn repair. A system should therefore retain generated content as a candidate action and separately determine when it may enter the meeting based on continually updated interaction state. Interruption and turn-taking research suggests that task boundaries are generally more appropriate opportunities for support than moments during task execution, and that determining whether a turn has been released requires multiple semantic, syntactic, prosodic, and gaze cues~\cite{bailey2006need,sacks1974simplest,skantze2021turn}. Accordingly, the system should consider whether participants are still developing an idea, whether the current turn has been released, and whether the discussion is transitioning between topics or activities before deciding to execute immediately or continue waiting.

\par \textbf{DC3: Continually re-evaluate waiting candidate actions until they reach an explicit disposition.} \textbf{F4} shows that while a candidate action waits for an opportunity to intervene, participants may resolve the underlying issue, the discussion may move to a new topic, or another participant or AI action may provide equivalent support. The system should therefore continually use the latest conversation state to re-evaluate whether the need addressed by an action still exists, whether its content remains relevant, and whether equivalent support has already been provided. Retaining candidate thoughts in a continuously evolving internal process provides a basis for such cross-turn re-evaluation~\cite{liu2025proactive}. In synchronous virtual meetings, each candidate action should then be executed, further deferred, merged with an overlapping action in the same agent's waiting set, or dropped according to that re-evaluation, preventing stale or unnecessary support from entering the meeting.

\section{A Behavioral Framework for Proactive Meeting Agents}
\par Drawing on our formative study, we propose a behavioral framework for proactive agents in synchronous virtual meetings. It addresses two interrelated challenges: \textit{structuring agent responsibilities} and \textit{regulating how actions enter ongoing interaction}. As shown in \autoref{fig:framework-overview}, coordination goals define the outcomes for which an agent is responsible and bound its perceived state and action space. A \textit{plan-and-pace} mechanism then separates candidate formation from execution authority and re-evaluates each action against the evolving meeting state until a final disposition.

\subsection{Organizing Agent Responsibilities Around Coordination Goals}

\par We propose organizing the scope of AI agents' responsibilities around \textit{coordination goals}. A coordination goal defines a responsibility in terms of the desired outcome that an agent seeks to sustain or bring about in a meeting. For example, progress management aims to help a team advance through its agenda within limited time, whereas shared context maintenance aims to keep the history of the discussion and its collaborative outcomes jointly traceable. The goal then serves to select the agent's inputs and outputs: its inputs comprise the meeting information needed to assess whether the goal requires support, while its outputs are limited to actions that advance that goal. Organizing different support behaviors around a stable coordination purpose gives each responsibility a clear, interpretable boundary and helps participants associate an agent's actions with relatively consistent expectations of its responsibilities and capabilities, thereby addressing \textbf{DC1}.

\par We derived these goals from the formative interventions and the meeting literature reviewed above. Two researchers independently extracted their coordination purposes, compared and merged overlapping groupings, and discussed cross-category cases. This yielded four goals and eight coordination objects that translate them into perception and action scopes. We do not claim that these goals and objects are exhaustive or fully orthogonal. Rather, they provide an evidence-grounded starting point that future work can extend.

\subsubsection{Progress Management}
\par Progress management concerns how a team uses limited time and advances work within a jointly agreed structure. Agenda and time awareness regulate attention and pace~\cite{bicharra2004cutting,orebaek2020beacon}; clear goals reveal drift~\cite{chen2025we}; and meeting phases align current activity with task progression~\cite{park2024coexplorer}. It includes two objects:
\begin{itemize}[nosep]
    \item \textbf{Meeting Time.} The meeting's duration and its allocation across topics and activities. Coordination aligns elapsed and remaining time with unfinished work to regulate discussion pace~\cite{orebaek2020beacon}.
    \item \textbf{Task Progression.} The discussion's position relative to the meeting goal, agenda, and task phase. Coordination focuses attention on the current issue~\cite{bicharra2004cutting,chen2025we} and advances once the necessary outcome is reached~\cite{park2024coexplorer}.
\end{itemize}

\subsubsection{Shared Context Maintenance}
\par Shared context maintenance turns ephemeral speech into a jointly referenceable information base. Externalized conversation supports context recovery~\cite{son2023okay,lee2025since}, structured records trace idea development~\cite{chandrasegaran2019talktraces,chen2023meetscript}, and organized outcomes support later decisions and tasks~\cite{chen2025meetmap,asthana2025summaries}. This extends grounding and awareness in collaboration~\cite{clark1991grounding,dourish1992awareness} through two objects:
\begin{itemize}[nosep]
    \item \textbf{Discussion History.} The ideas, rationales, questions, and concerns raised during a meeting, together with who introduced them, when they appeared, and how they relate to one another. Coordinating this object enables a team to trace ``who proposed what'' and how the discussion developed~\cite{chandrasegaran2019talktraces,chen2023meetscript,chen2025meetmap}.
    \item \textbf{Collaborative Outcomes.} The decisions, commitments, and action items produced through discussion, together with issues that remain unresolved. Coordinating this object enables members to understand what the team has established, what needs to happen next, and which matters still require discussion~\cite{chen2025meetmap,asthana2025summaries}.
\end{itemize}

\par Discussion history and collaborative outcomes correspond to the process and outcome layers of shared context, respectively. Discussion history preserves the origins and rationale of collaborative outcomes, allowing members to trace how a decision emerged. Collaborative outcomes consolidate the decisions, commitments, and unresolved issues from the discussion history that remain consequential for subsequent work, allowing the team to continue from a jointly recognized result. New contributions extend the discussion history and may also update or supersede existing collaborative outcomes.

\subsubsection{Interaction Regulation}
\par Interaction regulation concerns how members gain speaking opportunities, contributions advance collective judgment, and a socioemotional environment emerges. Meeting quality depends on speech distribution, overlap, questioning, and consensus~\cite{samrose2021meetingcoach}; responses also shape relationships and climate~\cite{meinecke2015social,schneider2018positive}. Because interventions must be interpreted and accepted by members~\cite{houtti2025observe}, this goal includes three objects:
\begin{itemize}[nosep]
    \item \textbf{Participation Opportunities.} Participants' opportunities to enter the current discussion, including whether they can obtain, hold, and regain the floor. Speaking opportunities in multi-party conversation are jointly coordinated through interaction~\cite{sacks1974simplest,skantze2021turn}. Coordinating this object means preventing speaking opportunities from remaining concentrated among a small number of members and preserving appropriate space for members who have not yet entered the discussion~\cite{houtti2025observe}.
    \item \textbf{Group Deliberation.} How participants' questions, ideas, and concerns are acknowledged, related, and integrated, and how multiple contributions lead through comparison, disagreement management, and convergence to a collective judgment or next action. Members rely on evidence such as responses to establish mutual understanding~\cite{clark1991grounding}, while representing relations of support, opposition, and response among ideas can help a team understand its decision process~\cite{chen2025meetmap}. Reflection on meeting goals can further help teams reprioritize and formulate subsequent action~\cite{chen2025we}.
    \item \textbf{Interaction Climate.} The socioemotional environment participants jointly create in a meeting, including whether members feel respected and supported, can safely voice questions or dissent, and experience support, tension, or relational conflict. Psychological safety affects members' willingness to take the interpersonal risks involved in raising questions, admitting mistakes, or expressing a different view~\cite{edmondson1999psychological}. Constructive contributions in meetings likewise need supportive responses to improve positive group affect~\cite{schneider2018positive}. Coordinating this object means sustaining an interaction environment that accommodates disagreement and open expression.
\end{itemize}

\subsubsection{Information Augmentation}
\par Information augmentation concerns helping a team obtain information needed for the current discussion but not yet available within the meeting. This goal contains a single coordination object: \textbf{Information}. Information needs vary across participants and specific contexts~\cite{mcgregor2017more}. Information augmentation therefore requires identifying emerging information needs from the conversation and selecting resources relevant to the current discussion~\cite{liu2023visual,xia2023crosstalk}. Together, these processes determine whether external information can become usable knowledge for the ongoing discussion.

\subsection{Regulating Agent Actions Through Plan-and-Pace}
\par Coordination goals define responsibility, but systems must still regulate how support actions are formed, retained, and executed (\textbf{DC2}, \textbf{DC3}). In \textit{plan-and-pace}, a planning loop forms candidates from the goal and meeting state, while a pacing loop repeatedly decides whether to execute, defer, merge, or drop them as the meeting evolves. Actions thus remain revisable proposals rather than immediate trigger outputs.

\par For an agent, the framework specifies four elements: a coordination goal $G$, a perceived meeting state $P_t$ at time $t$, an action space $A$, and a waiting set $W\subseteq A$. $G$ is a structured definition of responsibility comprising a desired outcome and the coordination objects covered by that responsibility. $A$ denotes all well-formed action instances available to the agent within this scope of responsibility. Each instance contains an action type, the content or parameters required for execution, and the output channel, creation time, and contextual basis needed for subsequent re-evaluation. $W$ stores action instances that have been formed as candidates but have not yet reached a final disposition. The coordination objects in $G$ determine which meeting information is represented in $P_t$ and constrain the actions in $A$ that may act on those objects. Different responsibilities may therefore produce different state representations from the same meeting environment. For example, progress management may rely primarily on elapsed time, the agenda, and the transcript, whereas interaction regulation may also attend to relations among contributions and recent responses. $P_t$ may be constructed from voice activity, transcripts, chat, shared workspaces, meeting metadata, and other available signals. Its contents depend on the coordination objects in $G$ and on what the system can reliably observe and infer from the meeting.

\subsubsection{Planning Loop: Forming Candidate Actions}
\par The \textit{planning loop} reads the current meeting state $P_t$ and assesses, with respect to the desired outcome in $G$, whether the coordination objects covered by the goal require support. When it identifies a support need, the loop forms appropriate action instances within the constraints of $A$, producing the candidate-action set for the current cycle, $A'_t \subseteq A$; when no support is needed, $A'_t=\varnothing$. Each candidate action in $A'_t$ is associated with one or more coordination objects in $G$. The set is then added to $W$, but its actions do not automatically receive authority to enter the meeting. This separation makes the need to support a coordination object a basis for forming a candidate action, rather than sufficient reason to interrupt the shared interaction immediately.

\subsubsection{Pacing Loop: Continually Re-evaluating Candidate Actions}
\par When $W$ is nonempty, the \textit{pacing loop} continually re-evaluates its candidate actions against the updated $P_t$. This evaluation considers three questions: whether the current interaction permits the action to enter, whether the coordination object targeted by the action still requires support, and whether the action's content and intended effect remain relevant, necessary, and not already covered by other support. Each evaluation assigns every candidate action one of four dispositions:

\begin{itemize}[nosep]
    \item \textbf{Execute.} The coordination object still requires support, the action remains relevant, and the current interaction offers an appropriate opportunity to intervene.
    \item \textbf{Defer.} The coordination object still requires support and the action remains valuable, but the current moment falls within an unfinished turn, a thinking pause, or another period unsuitable for intervention.
    \item \textbf{Drop.} The coordination object no longer requires support, or the action has become redundant, contradictory, or stale.
    \item \textbf{Merge.} $W$ contains actions that target the same or closely related objects, overlap in content, and can be expressed compatibly; the loop replaces them with a single, more concise candidate action.
\end{itemize}

\par \textit{Execute} and \textit{drop} remove the corresponding actions from $W$; \textit{defer} retains them for subsequent re-evaluation; and \textit{merge} produces a combined candidate action that the \textit{pacing loop} may then execute or continue to hold. The \textit{planning loop} and \textit{pacing loop} operate relatively independently and are connected through $W$: the former proposes what the agent could do, while the latter manages those proposals from waiting through final disposition as the meeting unfolds. The \textit{pacing loop} therefore determines not only when a candidate action enters the interaction, but also whether and in what form it enters, thereby changing the number and content of the actions that ultimately reach the meeting.

\par \autoref{alg:plan-and-pace} formalizes these parallel loops. \texttt{ObserveMeetingState} constructs $P_t$ from $G$, and \texttt{PlanActions} produces $A'_t$ from $G$, $P_t$, and $A$. \texttt{PaceActions} evaluates a snapshot $\widehat{W}_t$ against the latest state and output-channel availability, returning tagged dispositions $D_t$. Their target sets are pairwise disjoint and cover $\widehat{W}_t$, with at most one \textit{execute}, preventing duplicate updates and multiple executions per cycle. Merged and newly planned actions are evaluated in a subsequent cycle; concurrent changes to $W$ are atomic.

\subsubsection{Action Execution and State Feedback}

\par Once it receives authority to act, a candidate proposal is converted through its associated output channel into an observable action on the meeting environment. Because each action is associated with coordination objects in $G$, its execution may change the state of a target object and may also affect the information visible to participants, their shared attention, and the subsequent discussion. These effects update the meeting environment, from which the agent constructs the next perceived state $P_{t+1}$ and re-enters the \textit{planning loop} and \textit{pacing loop}. Execution is therefore not the endpoint of the process, but an input to the next round of perception, candidate-action formation, and re-evaluation.

\section{Chorus: A Multi-Agent Instantiation of the Framework}
\par We implemented the framework in \textit{Chorus}, mapping its four coordination goals to four agents: \textit{Tao}, \textit{Nora}, \textit{Iris}, and \textit{Scout}. Each agent has a distinct identity, responsibility description, and worksite, providing a recognizable source of responsibility (\textbf{DC1}), and independently applies \textit{plan-and-pace} as the meeting evolves (\textbf{DC2}, \textbf{DC3}). This multi-agent configuration is an instantiation choice rather than an architectural requirement.

\begin{figure*}[t]
    \centering
    \includegraphics[width=\textwidth]{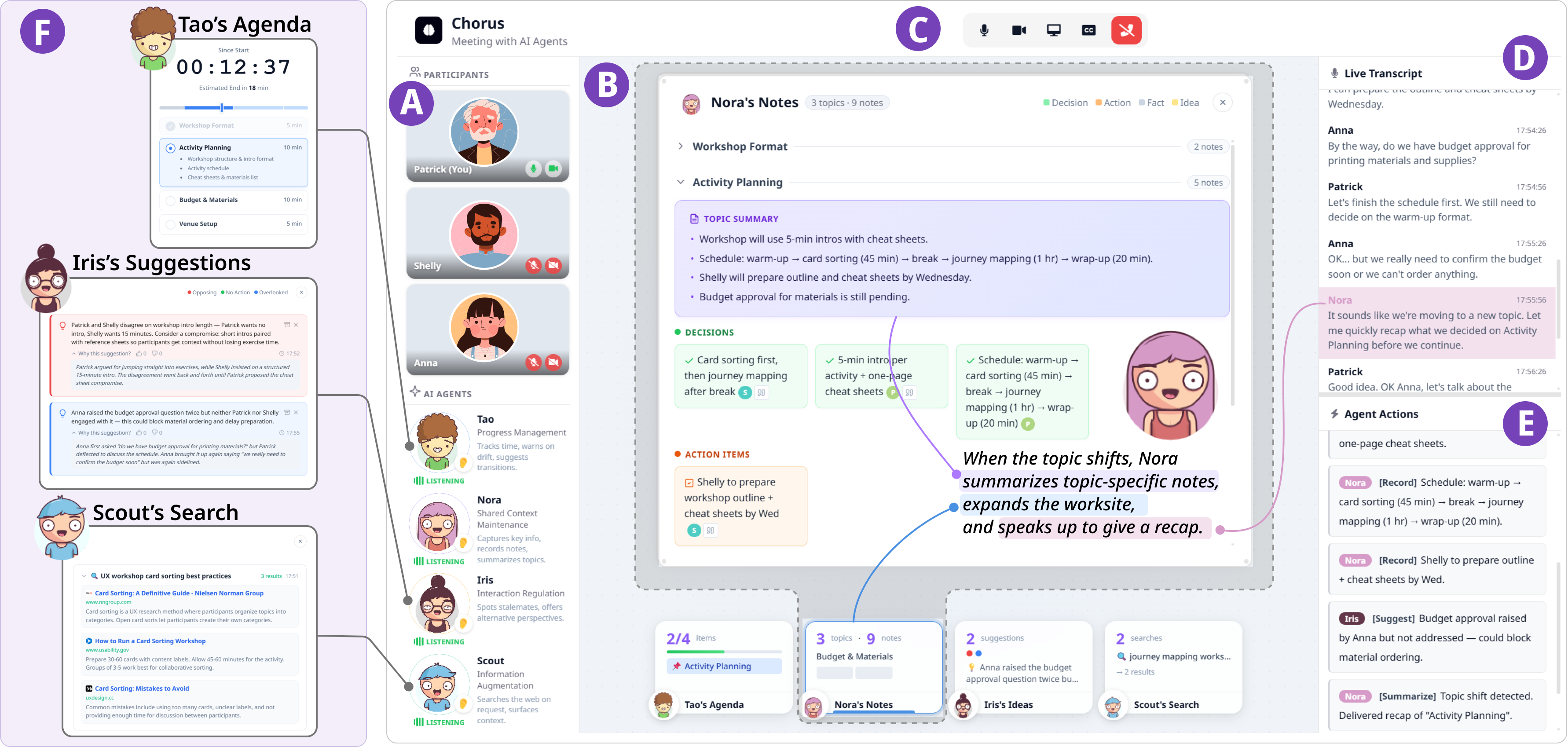}
    \caption{The \textit{Chorus} meeting interface. (A) Human participants and four visible agents; (B) the shared workspace and the currently expanded worksite; (C) standard meeting controls; (D) the live transcript; (E) a log of executed agent actions; and (F) detailed views of the worksites for \textit{Tao}, \textit{Iris}, and \textit{Scout}.}
    \Description{The meeting view places human participants and four AI agents on the left, a shared workspace in the center, and the live transcript and action log on the right. Each agent has a distinct avatar, a responsibility description, and a visible runtime state. The central workspace displays Nora's structured notes, with thumbnails of all four worksites below. When the topic shifts, Nora summarizes the discussion, expands her worksite, and gives a spoken recap that appears in the transcript. Insets show Tao's timer and agenda, Iris's suggestions about a disagreement and an overlooked concern, and Scout's search results.}
    \label{fig:chorus-interface}
\end{figure*}

\subsection{Meeting Interface}

\par As shown in \autoref{fig:chorus-interface}, \textit{Chorus} augments a conventional video-meeting layout with a shared workspace and visible agent states, allowing participants to continually recognize each agent, its responsibility, where its outputs appear, and what it is doing. The interface transmits participants' audio and video over WebRTC while synchronizing the live transcript and shared-workspace state. It comprises the following main components.

\par \textbf{Participant Panel.} The panel displays both human participants and AI agents. Each human participant is represented by their name, video feed, and audio and video status. Each agent has a distinct name, avatar, and concise responsibility description. The interface also summarizes each agent's runtime state as \textit{listening}, \textit{thinking}, \textit{waiting}, or \textit{acting}. \textit{Thinking} indicates that the system is forming or re-evaluating a candidate action; \textit{waiting} indicates that the agent's waiting set contains an action that has not reached a final disposition; \textit{acting} indicates that an action is being executed; and the agent otherwise appears as \textit{listening}. These states help participants understand the agent's current activity.

\par \textbf{Shared Workspace.} Each agent has a \textit{worksite} aligned with its responsibility, presenting agenda and time information, structured notes, discussion suggestions, or search results. The main area displays the currently selected worksite in full, while thumbnails along the bottom retain an overview of the other worksites. Participants may switch between worksites and directly edit their contents. Agents manage their own worksites through predefined APIs and may request that a worksite be brought into focus when an approved action requires shared attention. Each agent can write only to its own worksite, whereas participant edits are synchronized with the meeting environment and become part of subsequent agent perception. The interface thus keeps output location, action source, and responsibility aligned while preserving participant control.

\par \textbf{Live Transcript.} The transcript displays meeting utterances with speaker identities and timestamps. It provides participants with a reviewable discussion record and serves as a common input to all four agents. Spoken agent actions also enter the transcript, making their public actions part of the subsequent meeting state.

\par \textbf{Action Log and Meeting Controls.} The action log chronologically records the responsible agent, action type, and primary content of each executed action, allowing participants to review what the AI has done. Candidate actions that are still waiting or have been dropped do not appear in this log. The control bar provides standard controls for the microphone, camera, screen sharing, captions, and leaving the meeting.

\subsection{Four Role-Specialized Agents}
\label{sec:chorus-agents}

\par To demonstrate how the framework can be instantiated in a working prototype, we implemented six of its eight coordination objects in \textit{Chorus}, covering all four coordination goals. \textit{Tao} handles meeting time and task progression; \textit{Nora}, discussion history and collaborative outcomes; \textit{Iris}, group deliberation; and \textit{Scout}, information. They reason primarily from transcripts, voice activity, meeting metadata, and workspace content. We describe how each responsibility maps to a perception scope, action space, and worksite.

\par \textbf{\textit{Tao}: Progress Management.} \textit{Tao}'s coordination goal covers two coordination objects: meeting time and task progression. To determine whether these objects require support, its perceived state includes the timestamped live transcript, the meeting's start and scheduled end times, and the timer, timeline, agenda cards, and current topic in its worksite. Within this scope of responsibility, \textit{Tao}'s action space contains three actions. \textit{Remind} prompts participants to plan when no agenda has been established; \textit{Set} extracts a structured agenda from the discussion and writes it to the worksite; and \textit{Warn} issues a brief reminder when an agenda item approaches its time limit or the discussion drifts from the current item. \textit{Remind} and \textit{Set} help the team establish and update task progression, whereas \textit{Warn} regulates the pace of discussion by coordinating meeting time with task progression. In the interface, \textit{Tao}'s worksite (\autoref{fig:chorus-interface}~F, top) uses a timer to show elapsed and estimated remaining meeting time, a timeline to present time allocation and current progress, and agenda cards to list topics, estimated durations, and the contents of the current topic.

\par \textbf{\textit{Nora}: Shared Context Maintenance.} \textit{Nora}'s coordination goal covers discussion history and collaborative outcomes. Its perceived state includes the live transcript, the current topic, and existing notes in its worksite, allowing \textit{Nora} to distinguish newly emerging content from information that has already been recorded. Its action space contains two actions. \textit{Record} silently appends cards for key ideas, rationales, questions, and concerns to notes organized by topic, thereby maintaining the discussion history. \textit{Summarize} organizes decisions, commitments, action items, and unresolved issues when it detects a topic transition or an intermediate outcome, thereby maintaining collaborative outcomes. \textit{Nora}'s worksite (\autoref{fig:chorus-interface}~B) organizes the meeting record into collapsible topic sections. Each section can display an intermediate summary and classify notes as decisions, action items, facts, or ideas, allowing participants to trace both how the discussion developed and what collaborative outcomes it produced. When a summary requires shared attention and is admitted for execution, \textit{Nora} expands the corresponding topic section and delivers a brief spoken recap, linking the editable record to the verbal summary.

\par \textbf{\textit{Iris}: Interaction Regulation.} \textit{Iris}'s coordination goal focuses on group deliberation. We excluded the other two objects---participation opportunities and interaction climate---because the meeting cues observable to our prototype provide limited evidence of whether participants wish to speak or how they experience an exchange. For instance, a participant who remains silent may simply prefer to listen or may have struggled to find an opening to speak. Similarly, while a transcript can capture what two participants disagree about, the disagreement itself reveals little about whether both feel comfortable voicing dissent or whether one feels their views have been dismissed. We therefore scoped \textit{Iris}'s role to deliberative difficulties that can be identified directly from what participants said and how others responded. Its perceived state includes contributions and response relations in the live transcript, together with suggestions already presented in its worksite. From this state, \textit{Iris} identifies three forms of deliberative difficulty: \textit{Opposing Views}, in which participants hold conflicting positions without a path toward comparison or convergence; \textit{Agreement Without Action}, in which the group has reached broad agreement but has not established a next step; and \textit{Overlooked Point}, in which a question or concern has been raised but not addressed. \textit{Iris}'s action space contains a single action type, \textit{Suggest}. Depending on the deliberative difficulty it detects, \textit{Iris} may propose a criterion for comparing opposing views, recommend a next step when agreement has not led to action, or bring an overlooked contribution back to the group's attention. \textit{Iris}'s worksite (\autoref{fig:chorus-interface}~F, middle) color-codes the three forms of difficulty and presents each intervention as a suggestion card. Each card retains the interactional problem identified by the system, the basis for the suggestion, and the suggestion itself, allowing participants to inspect why \textit{Iris} intervened and what issue the suggestion addresses. When shared attention is needed, \textit{Iris} also brings its worksite into focus and provides a brief spoken prompt.

\par \textbf{\textit{Scout}: Information Augmentation.} \textit{Scout}'s coordination goal focuses on information. Its perceived state includes the live transcript, explicit search requests, implicit information needs inferred from the discussion, and existing search results in its worksite.  \textit{Scout}'s action space contains \textit{Search}, which converts the identified need into a query and invokes a Web search API. \textit{Scout}'s worksite (\autoref{fig:chorus-interface}~F, bottom) creates a collapsible result section for each query and displays the query, result count, and retrieval time in the section header. Each result card presents a webpage title, source, summary, and link, allowing participants to trace external information and assess its relevance. 

\begin{figure*}[t]
    \centering
    \includegraphics[width=\textwidth]{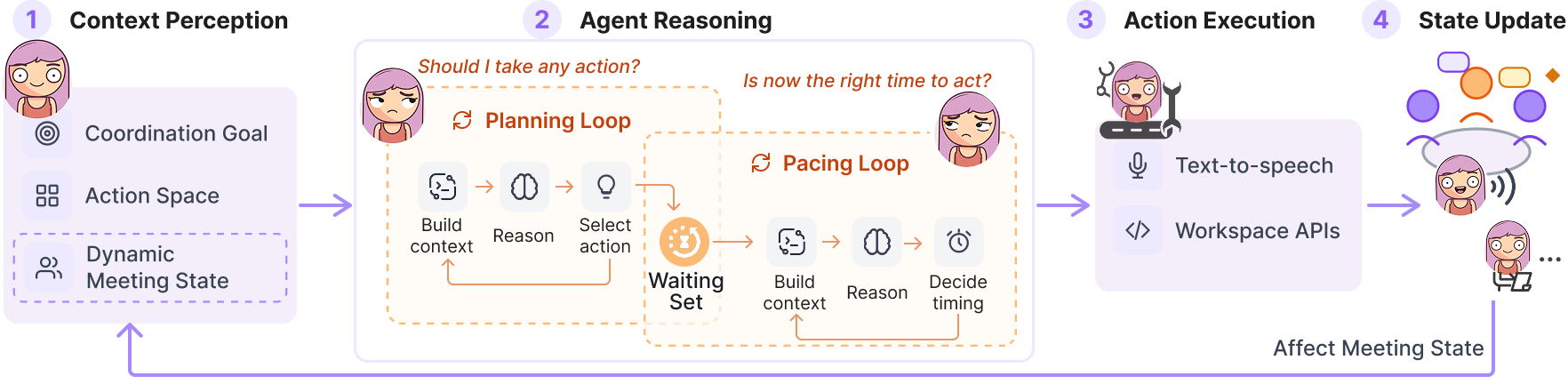}
    \caption{The four-stage runtime workflow of an agent in \textit{Chorus}. (1) Context perception organizes the agent's coordination goal, action space, and dynamic meeting state as reasoning input. (2) The reasoning process uses planning to form a candidate action and place it in the waiting set, after which pacing continually determines its disposition. (3) An action receiving an \textit{execute} disposition is delivered through speech or a workspace API. (4) The action's effects update the meeting state and are read by the next round of context perception.}
    \Description{The diagram shows four stages connected in a cycle. Context perception combines the agent's coordination goal, action space, and dynamic meeting state. During agent reasoning, the planning loop determines whether to propose an action and places selected actions in a waiting set. The pacing loop re-evaluates waiting actions to determine whether and when to act. Action execution uses text-to-speech or workspace APIs. The resulting changes update the meeting state and feed back into context perception.}
    \label{fig:agent-workflow}
\end{figure*}

\subsection{Agent Implementation and Workflow}

\par In \textit{Chorus}, $G_i$, $P_t^{(i)}$, $A_i$, and $W_i$ instantiate the framework for agent $i$. Each independently configured \textit{GPT-4o} instance has its own instructions, tools, and memory, while all share the transcript, interface state, and workspace content through an application-layer agent harness.

\subsubsection{Implementing Framework Concepts with an Agent Harness}

\par The coordination goal $G_i$ is encoded as the responsibility description in the agent's instructions (system prompt), specifying the coordination outcome that the agent seeks to sustain or bring about, the coordination objects for which it is responsible, and the boundaries of that responsibility. The planning and pacing prompts share this responsibility description but use different task instructions.

\par The agent's perceived state $P_t^{(i)}$ is derived from the shared meeting state $S_t$ at time $t$. $S_t$ contains transcript text with speaker identities and timestamps, voice activity, meeting time, interface focus, and the contents of all worksites in the shared workspace. This information represents the meeting environment jointly occupied by participants and agents. Before each agent inference, the system follows the perception scope defined for each agent in \autoref{sec:chorus-agents}, selecting and organizing responsibility-relevant information from $S_t$ to form $P_t^{(i)}$. The four agents therefore reason over the same shared meeting state while receiving inputs organized around their respective responsibilities.

\par The action space $A_i$ is implemented as a set of function tools exposed to the agent. Each executable action corresponds to a named tool, and each agent receives only the tool set associated with its own action space, as described in \autoref{sec:chorus-agents}. The tool set constrains what the agent can do in the system.

\par The waiting set $W_i$ is implemented as memory maintained by each agent for pending tool calls, including their arguments, creation times, and contextual bases. Planning and pacing are implemented as two LLM inferences with distinct task instructions: the former creates a candidate tool call, whereas the latter determines the disposition of waiting actions.

\subsubsection{Agent Runtime Workflow}

\par As shown in \autoref{fig:agent-workflow}, the implementation elements described above operate together as a continuous four-stage cycle. Each agent constructs responsibility-relevant input from the shared meeting state, uses planning to form candidate actions and pacing to regulate them, executes admitted actions, and incorporates their effects into the next cycle.

\par \textbf{Stage 1: Context Perception.} Before each reasoning cycle, the system updates the shared meeting state with recent transcripts, voice activity, meeting time, interface focus, and worksite content. It then follows the agent's perception scope to select and organize information relevant to that agent's responsibility. This agent-specific input is combined with the responsibility instructions and available function tools to provide the context for planning or pacing.

\par \textbf{Stage 2: Agent Reasoning.} Planning determines whether the agent should propose an action under the current meeting conditions. Every 10 seconds, the system constructs a planning prompt from the agent's responsibility instructions, planning-task instructions, current agent-specific input, and available function tools (\textit{Build context}). \textit{GPT-4o} evaluates the meeting state (\textit{Reason}) and, when support is warranted, returns a tool call (\textit{Select action}). Rather than executing the call immediately, the system stores it as a candidate action in the agent's pending-action memory.

\par When pending-action memory is nonempty, pacing re-evaluates candidates every 3 seconds. Spoken actions must first pass a 2-second silence gate; silent updates to an agent's own worksite are exempt. For eligible candidates, a prompt combines responsibility and pacing instructions, updated agent-specific input, and pending actions. \textit{GPT-4o} assesses continuing need, relevance, and channel appropriateness, then assigns \textit{execute}, \textit{defer}, \textit{merge}, or \textit{drop}; at most one action executes per cycle.

\par \textbf{Stage 3: Action Execution.} After receiving an \textit{execute} disposition, a candidate tool call enters the action-execution stage. Tools such as \textit{Record}, \textit{Set}, \textit{Suggest}, and \textit{Search} use workspace APIs to add, update, or organize content in the corresponding worksite. Actions requiring speech are synthesized with \textit{GPT-4o-mini-tts} and played to all participants. Because the four agents maintain separate pending-action memories, multiple actions may receive \textit{execute} dispositions at similar times. Actions that only update their respective worksites without changing the shared focus can execute independently, whereas access to speech and shared-workspace focus is serialized. When multiple agents request either resource simultaneously, the system grants the earliest request; the remaining candidates stay in their originating agents' memories for subsequent re-evaluation.

\par \textbf{Stage 4: State Update.} Spoken actions enter the transcript, while worksite and focus changes return to the shared state alongside subsequent participant speech and edits. The next perception stage incorporates these changes, allowing planning and pacing to account for both human activity and prior agent actions.

\section{User Study 1: Experiencing Role-Specialized and Generalist Meeting Support}
\par This study compared proactive meeting support distributed across specialized agents with the same responsibilities consolidated in one generalist agent. We examined participants' understanding, perceived usability and effectiveness, adoption intention, and workload. The comparison focused on the trade-offs participants experienced under these two configurations rather than establishing one as universally superior.

\subsection{Study Design}

\subsubsection{System Conditions}
\par We employed a within-triad design in which each three-person group completed one meeting task with each of two system configurations.

\par In the \textbf{role-specialized configuration (\textit{Chorus})}, four continuously visible agents had distinct identities, responsibility descriptions, and worksites: \textit{Tao} supported agendas, time, and progress; \textit{Nora} organized discussion content and outcomes; \textit{Iris} supported deliberation by clarifying alternatives and facilitating progress; and \textit{Scout} addressed external information needs.

\par In the \textbf{generalist configuration (Baseline)}, a single continuously visible \textit{Meeting Assistant} provided the same four categories of support. The interface retained the same four worksites and capability descriptions, but all proactive actions and responses to explicit requests originated from the \textit{Meeting Assistant} as a single source rather than from separate responsibility holders.

\par The two configurations shared the base model, generation parameters, task information, meeting-state inputs, output channels, planning and pacing frequencies, acoustic gate, shared-resource rules, and overall capability scope. They differed in how these capabilities were organized across agents. In \textit{Chorus}, each agent's instructions defined its assigned responsibility, its available tools bounded the actions it could take, and its pending-action memory retained candidates within that responsibility. In Baseline, one agent received the combined responsibility instructions and tool set and maintained a single pending-action memory. Both configurations provided the same meeting-support functions, but \textit{Chorus} assigned instructions, tools, and pending actions to individual agents according to their responsibilities, whereas Baseline combined them within one agent. The comparison therefore examined how participants understood and experienced these two ways of organizing the same meeting support.

\subsubsection{Participants}
\par We recruited 12 participants (\textbf{F1}--\textbf{F12}; 3 females and 9 males; ages 20--28) from a university through email and word of mouth. Eligibility was limited to people with substantial experience in virtual meetings (at least once per week) and prior experience using AI meeting tools. All participants provided informed consent before the study and received a gift card worth approximately \$15 after completing it.

\subsubsection{Tasks and Condition Balancing}

\par We designed two collaborative meeting tasks. In the \textbf{course-project planning} task, the group selected a project from several candidate directions and developed an initial plan covering the project goal, core functionality, implementation scope, and division of work. In the \textbf{campus-event planning} task, the group selected an event that could be implemented under specified time and resource constraints and developed its theme, primary format, budget and venue arrangements, and implementation plan.

\par Before each task, the three participants jointly read materials describing the scenario and meeting goal, and each received a private role description visible only to them. The roles encoded different positions, priorities, and constraints. In the course-project task, for example, one participant was outcome-oriented and favored more innovative and ambitious ideas; another prioritized feasibility and workload and favored a plan that could be completed reliably within the available time; and the third focused on target-user needs and course-evaluation criteria, emphasizing the project's practical value. Because participants saw only their own role information, the task introduced information asymmetry and partially conflicting objectives that encouraged active information sharing, negotiation, and coordination toward a joint decision.

\par To reduce potential task and order effects, we fully crossed the two system orders (\textit{Chorus}--Baseline and Baseline--\textit{Chorus}) with the two task orders (course project--campus event and campus event--course project), producing four assignments. One triad was assigned to each. Each system therefore appeared equally often in the first and second meeting and was paired equally often with each task.

\subsection{Procedure}

\par The study comprised two rounds of system use followed by one comparative interview. Participants first received an introduction to the interface and interaction mechanisms of the first system and completed a brief practice activity. The three participants then read the shared background for the first task and their private role descriptions, moved to separate rooms, and used the system in a 30-minute meeting to produce a concrete, actionable plan. We did not assign a meeting chair or prescribe a discussion sequence. Immediately afterward, participants independently completed the post-condition questionnaire.

\par After a short break, participants received an introduction to the second system and completed the corresponding practice activity. They then read the materials for the second task, completed another 30-minute meeting with the other configuration, and independently answered the same post-condition questionnaire. \autoref{tab:study1-questionnaire} presents the complete questionnaire: \textbf{Q1}--\textbf{Q6} assessed responsibility understanding; \textbf{Q7} and \textbf{Q8} assessed perceived usability; \textbf{Q9} assessed future use intention; \textbf{Q10} assessed perceived support effectiveness; and \textbf{Q11}--\textbf{Q15} drew on five NASA-TLX dimensions relevant to remote collaboration to assess workload. All items used seven-point Likert agreement scales.

\begin{table*}[tp]
\centering
\caption{Post-condition questionnaire items and results of Study 1 ($N=12$). All items used seven-point agreement scales. $\Delta$ denotes \textit{Chorus} minus Baseline. Higher values are more favorable except for Q6, Q11, Q12, Q14, and Q15.}
\label{tab:study1-questionnaire}
\Description{The table compares questionnaire responses from 12 participants using Chorus and Baseline in Study 1. Each of the 15 rows presents a questionnaire item, the mean and standard deviation for each configuration, and the difference between their means. Participants reported clearer responsibility boundaries and greater coherence of support functions with Chorus. Ratings for ease of use were similar across configurations, and workload ratings showed no consistent directional difference.}
\footnotesize
\setlength{\tabcolsep}{4pt}
\renewcommand{\arraystretch}{1.08}
\settowidth{\questionWidth}{Q15\textbf{\textit{Chorus} M (SD)}\textbf{Baseline M (SD)}$-1.08$}
\begin{tabular}{@{}c p{\dimexpr\textwidth-8\tabcolsep-\questionWidth\relax} c c c@{}}
\toprule
\textbf{\#} & \textbf{Item} & \textbf{\textit{Chorus} M (SD)} & \textbf{Baseline M (SD)} & \textbf{$\Delta$} \\
\midrule
\multicolumn{5}{@{}l}{\textit{Responsibility Understanding}} \\
Q1 & After experiencing this meeting, I could explain what responsibilities the system actually assumed. & 5.50 (0.80) & 4.58 (0.90) & +0.92 \\
Q2 & I could distinguish the purposes of the system's different support functions. & 5.67 (0.89) & 4.83 (0.94) & +0.83 \\
Q3 & When the system acted, I could understand what meeting need it was responding to. & 5.33 (1.23) & 4.75 (1.06) & +0.58 \\
Q4 & The system's actual actions were consistent with the responsibilities or capabilities introduced to me. & 5.25 (0.87) & 4.67 (1.07) & +0.58 \\
Q5 & As the meeting progressed, I formed stable expectations about what support the system would provide. & 5.58 (0.79) & 4.92 (1.24) & +0.67 \\
Q6 & I was sometimes unsure why a system action occurred or which support responsibility it represented. & 3.17 (1.19) & 4.25 (1.22) & $-1.08$ \\
\midrule
\multicolumn{5}{@{}l}{\textit{Perceived Usability, Use Intention, and Support Effectiveness}} \\
Q7 & This system was easy to learn and use. & 5.42 (1.00) & 5.25 (0.97) & +0.17 \\
Q8 & The system's different support functions were organized coherently. & 5.75 (1.29) & 5.00 (1.04) & +0.75 \\
Q9 & If I participated in similar collaborative meetings in the future, I would be willing to continue using this system. & 5.17 (0.83) & 4.50 (1.17) & +0.67 \\
Q10 & The support provided by the system effectively advanced the meeting discussion and task progress. & 5.83 (1.11) & 5.42 (0.67) & +0.42 \\
\midrule
\multicolumn{5}{@{}l}{\textit{Task Load}} \\
Q11 & Completing the task required substantial mental and perceptual activity, such as thinking, deciding, calculating, remembering, looking, or searching. & 3.67 (1.15) & 3.25 (1.14) & +0.42 \\
Q12 & While completing the task, I felt substantial time pressure and the pace was hurried. & 3.08 (1.00) & 3.42 (1.31) & $-0.33$ \\
Q13 & I successfully accomplished the task I had just been asked to complete. & 5.08 (1.16) & 4.92 (1.08) & +0.17 \\
Q14 & I had to work very hard to achieve my level of performance in the task. & 3.50 (1.09) & 3.17 (1.03) & +0.33 \\
Q15 & While completing the task, I felt insecure, discouraged, irritated, stressed, or annoyed. & 2.75 (0.75) & 3.00 (1.21) & $-0.25$ \\
\bottomrule
\end{tabular}
\end{table*}

\par After both rounds, the researcher conducted a semi-structured comparative interview with each triad. Participants were asked to recall specific system actions from the two meetings and compare the configurations in terms of responsibility organization, system use, attentional demands, and overall preference. The researcher followed up on within-group disagreement and experiences that ran counter to the dominant pattern, but did not require the group to reach consensus. All meetings and interviews were recorded with participants' informed consent.

\subsection{Data Analysis}
\par Given the limited sample, we used the questionnaire primarily to describe patterns of difference between the two configurations in this study. For each item, we compared response distributions, within-participant paired changes, and patterns within each of the four triads. We thematically analyzed the interviews, focusing on how participants understood system responsibilities and how the two configurations shaped perceived usability, support effectiveness, use intention, and workload. We then integrated questionnaire patterns, participants' recollections of specific events, and interview interpretations to organize the results around responsibility understanding and broader system experience.

\subsection{Results}
\par \autoref{tab:study1-questionnaire} summarizes the results for all questionnaire items.

\subsubsection{Clearer Responsibility Understanding and Agent-Specific Error Attribution in Chorus}

\leavevmode\par \textbf{Perceived responsibility organization was clearer in \textit{Chorus}.} \textbf{Q1}--\textbf{Q5} were all higher under \textit{Chorus} than under Baseline, and all four triads showed the same directional pattern across these five items. The individual paired results likewise showed that 8--10 participants rated \textit{Chorus} higher on each of \textbf{Q1}--\textbf{Q5}; the remaining participants gave the two configurations the same rating, and no participant rated Baseline higher on any of these items. For the negatively worded \textbf{Q6}, all 12 participants gave \textit{Chorus} a lower rating than Baseline ($M=3.17$ vs.\ $4.25$). These results indicate that, within the four triads studied, participants found the scope and purpose of \textit{Chorus}'s responsibilities easier to understand and judged its actions as more consistent with the responsibility expectations they had formed.

\par \textbf{Agent identity served as an anticipatory cue for interpreting actions.} The questionnaire revealed a difference in perceived responsibility organization, while the interviews helped explain how participants formed these understandings. Under Baseline, participants described having to infer from the content of each action whether the \textit{Meeting Assistant} in the Baseline was managing progress, recording the discussion, or offering a suggestion. By contrast, nine participants described agent identity in \textit{Chorus} as an advance cue to an action's purpose. \textbf{F2} explained, ``\textit{As soon as Tao started speaking, I didn't need to hear the whole message to know it was probably about time or progress.}'' These accounts suggest that the direct mapping between agent identity and responsibility helped participants understand why an action was occurring as they received its content.

\par \textbf{Responsibility specialization allowed some participants to localize errors and trust judgments.} Under Baseline, four participants said that one error made them more cautious about other kinds of support subsequently provided by the \textit{Meeting Assistant}, because all of its actions came from the same source. \textbf{F4} recalled, ``\textit{It had just recorded what we agreed on incorrectly, so when it later offered a suggestion, I also wondered whether it had misunderstood us again.}'' Under \textit{Chorus}, by contrast, five participants said that they evaluated the trustworthiness of different agents separately. \textbf{F10} explained, ``\textit{Iris didn't handle that intervention very well, but I still looked at Nora's notes afterward. I wouldn't treat everything as unreliable just because one suggestion was poor.}'' This contrast suggests that, for some participants, an error under a single identity could influence how they judged the assistant's other actions, whereas specialized responsibility identities allowed a problem to be attributed to a specific source and the corresponding trust adjustment to remain bounded to that responsibility.

\subsubsection{The Two Configurations Create Different Trade-offs in System Use}

\leavevmode\par \textbf{Participants found both configurations easy to use and capable of supporting meeting progress, while rating \textit{Chorus} more highly for support organization and progress support.} Participants gave the two configurations similar ratings for ease of learning and use (\textbf{Q7}: $M=5.42$ vs.\ $5.25$). They also generally agreed that both configurations effectively advanced the discussion and task, with a higher rating for \textit{Chorus} (\textbf{Q10}: $M=5.83$ vs.\ $5.42$). The larger descriptive difference concerned the coherence of support organization, for which \textit{Chorus} again received a higher rating (\textbf{Q8}: $M=5.75$ vs.\ $5.00$). Interviews helped explain why participants found \textit{Chorus}'s organization more coherent. Six participants said that the stable one-to-one mapping among agent, responsibility, and worksite made the relationship among different forms of support more explicit. \textbf{F5} explained, ``\textit{Both systems had four worksites, but in Chorus each worksite had someone fixed in charge. With only one assistant, it felt more like it was constantly switching among different roles.}''

\par \textbf{Workload did not show a consistent directional difference.} \textit{Chorus} received slightly higher ratings for mental demand and effort than Baseline (Q11: $3.67$ vs.\ $3.25$; Q14: $3.50$ vs.\ $3.17$), while temporal demand was slightly lower (Q12: $3.08$ vs.\ $3.42$). At the same time, participants reported slightly higher perceived task performance (Q13: $5.08$ vs.\ $4.92$) and slightly lower frustration (Q15: $2.75$ vs.\ $3.00$). These item-level differences were small at both the individual and triad levels and did not form a consistent pattern favoring one configuration across all workload dimensions. Some participants associated additional effort with tracking multiple visible sources, whereas others said that the explicit identity--responsibility mapping reduced the effort required to determine what kind of support an action represented and whom to ask for follow-up. \textbf{F3} summarized the trade-off: ``\textit{When one assistant acted, I first had to decide whether it was recording, facilitating, or looking something up. With four agents, that step was more direct, but when they acted in succession, I still had to keep track of who had just updated what.}'' These accounts offer one possible explanation for the mixed questionnaire pattern.

\par \textbf{Use intention varied with participants' anticipated meeting needs.} The mean \textbf{Q9} rating was higher for \textit{Chorus} than for Baseline ($M=5.17$ vs.\ $4.50$), but this tendency was not uniform: seven participants rated \textit{Chorus} higher, three rated Baseline higher, and two gave the same rating. Interviews suggested that this variation was related to the use situations participants envisioned. Those who favored \textit{Chorus} typically imagined information-dense or longer meetings, or meetings that simultaneously required recording, facilitation, and information retrieval. \textbf{F1} said, ``\textit{When things get complex, I want to know who is responsible for what, so if something goes wrong, I know whom to go to.}'' Participants who favored Baseline valued the simplicity of a single support source and anticipated that short or routine meetings would not require them to track multiple responsibility holders. \textbf{F12} explained, ``\textit{If it's just a short sync, one assistant is enough. Four roles make the setup feel more complicated than the task itself.}''

\section{User Study 2: How Pacing Regulates Proactive Agent Participation}
\par This study examined when and whether candidate actions should enter a meeting. For proactive meeting agents, detecting silence does not necessarily mean that the conversation has made the floor available to AI. Moreover, an action that is appropriate when generated may become redundant or stale as the discussion unfolds. We therefore compared \textit{With-Pacing} and \textit{Without-Pacing} to examine whether continually re-evaluating candidate actions enabled agents to intervene in ways that better fit the meeting's progression, and what benefits and costs this continual re-evaluation introduced.

\subsection{Study Design}

\subsubsection{System Conditions}

\par We used a within-triad design. Both conditions used the four specialized agents in \textit{Chorus}, with the same interface, worksites, planning process, candidate-action space, base model, and generation parameters. The conditions differed only in how candidate actions were handled after generation.

\par In the \textbf{With-Pacing condition}, candidate actions produced by planning first entered a waiting set. Every three seconds, the pacing loop re-evaluated all pending actions against the latest meeting state and decided whether to execute, defer, merge, or drop each action.

\par In the \textbf{Without-Pacing condition}, candidate actions entered a first-in, first-out queue and were executed at the first pause containing at least two seconds of silence. The system did not semantically re-evaluate, merge, or drop candidate actions after they had been generated.

\par Both conditions retained the shared-channel and safety constraints used in Study 1. We did not force the two conditions to execute the same number of interventions because canceling stale actions and merging redundant actions are themselves pathways through which pacing regulates agent participation. Accordingly, the study compares two complete action-regulation policies rather than isolating playback timing while holding action content and quantity constant.

\subsubsection{Participants and Tasks}

\par We recruited nine new participants (\textbf{F13}--\textbf{F21}; 4 females and 5 males; ages 21--33), who formed three triads. None had participated in Study 1. Recruitment criteria, informed-consent procedures, and compensation were the same as in Study 1, and we reused the two meeting tasks from that study.

\par The three triads received three different condition--task assignments: (1) \textit{With-Pacing} on the course-project task followed by \textit{Without-Pacing} on the campus-event task; (2) \textit{Without-Pacing} on the course-project task followed by \textit{With-Pacing} on the campus-event task; and (3) \textit{Without-Pacing} on the campus-event task followed by \textit{With-Pacing} on the course-project task. Thus, each condition appeared in both the first and second meeting and was paired with both tasks. Because three triads could not cover all four combinations of the two condition orders and two task orders, this arrangement reduced but did not eliminate possible order and task effects.

\subsection{Procedure and Measures}

\par The overall procedure followed Study 1. Each triad first became familiar with the first condition, completed one meeting task, and answered the post-condition questionnaire. Participants then became familiar with the second condition, completed the other task, answered the same questionnaire, and participated in a comparative group interview. In contrast to the questionnaire in Study 1, the post-condition questionnaire in Study 2 focused on the timing of agent actions. \textbf{Q1}--\textbf{Q3} assessed intervention timing, fit with meeting rhythm, and content relevance at delivery; \textbf{Q4} and \textbf{Q5} assessed perceived interruption and responsiveness, respectively; \textbf{Q6} assessed participants' ability to maintain their train of thought after an intervention; and \textbf{Q7} and \textbf{Q8} assessed perceived support effectiveness and future use intention. All items used seven-point Likert agreement scales and are presented in \autoref{tab:study2-questionnaire}. In the final interview, participants first recalled specific interventions from the two meetings. The researcher then asked participants to compare these interventions, focusing on whether they were appropriately timed, disruptive, delayed, or no longer relevant, and whether visible agent states affected when participants chose to speak or pause.

\par In addition to the questionnaires and interviews, we analyzed system logs and meeting recordings. The logs captured the generation, execution, content, and outcome of each candidate action, as well as successive pacing decisions under \textit{With-Pacing}. Two annotators independently reviewed each delivered intervention and coded whether it remained relevant, occurred at an appropriate moment, interrupted an unfinished turn, was taken up by participants, or required interactional repair. For actions canceled under \textit{With-Pacing}, the annotators reviewed the candidate content alongside the corresponding recording and judged whether the action should have been executed, deferred, or canceled. Disagreements were resolved through discussion.

\subsection{Results}

\par \autoref{tab:study2-questionnaire} summarizes all questionnaire items.

\begin{table*}[tp]
\centering
\caption{Post-condition questionnaire items and results of Study 2 ($N=9$). All items used seven-point agreement scales. $\Delta$ denotes \textit{With-Pacing} minus \textit{Without-Pacing}. Higher values are more favorable except for Q4.}
\label{tab:study2-questionnaire}
\Description{The table compares questionnaire responses from nine participants in the With-Pacing and Without-Pacing conditions of Study 2. Each of the eight rows reports a questionnaire item, the mean and standard deviation for each condition, and the difference between their means. Participants rated With-Pacing more favorably for intervention timing, fit with the meeting rhythm, content relevance, and continuity of thought. They reported less interruption but also rated support as less prompt.}
\footnotesize
\setlength{\tabcolsep}{4pt}
\renewcommand{\arraystretch}{1.08}
\settowidth{\questionWidth}{Q8\textbf{\textit{With-Pacing} M (SD)}\textbf{\textit{Without-Pacing} M (SD)}$-1.78$}
\begin{tabular}{@{}c p{\dimexpr\textwidth-8\tabcolsep-\questionWidth\relax} c c c@{}}
\toprule
\textbf{\#} & \textbf{Item} & \textbf{\textit{With-Pacing} M (SD)} & \textbf{\textit{Without-Pacing} M (SD)} & \textbf{$\Delta$} \\
\midrule
Q1 & The system intervened at appropriate moments. & 5.56 (0.88) & 4.22 (0.67) & +1.33 \\
Q2 & The timing of the system's actions fit the rhythm of the meeting. & 5.67 (0.71) & 4.11 (0.78) & +1.56 \\
Q3 & When the system provided support, its content remained relevant to the discussion at that moment. & 5.78 (0.67) & 4.56 (0.88) & +1.22 \\
Q4 & The system's interventions interrupted our discussion. & 2.67 (0.71) & 4.44 (0.88) & $-1.78$ \\
Q5 & The system provided support promptly when the group needed it. & 4.89 (0.78) & 5.67 (0.71) & $-0.78$ \\
Q6 & Even when the system intervened, I was able to maintain my train of thought and continue participating in the discussion. & 5.44 (0.73) & 4.44 (0.88) & +1.00 \\
Q7 & The support provided by the system effectively advanced the meeting discussion and task progress. & 5.44 (0.88) & 5.11 (0.78) & +0.33 \\
Q8 & If I participated in similar collaborative meetings in the future, I would be willing to continue using this system. & 5.33 (1.00) & 4.78 (0.67) & +0.56 \\
\bottomrule
\end{tabular}
\end{table*}

\subsubsection{Pacing Made Proactive Support More Selective and Reduced Stale Actions Entering the Meeting}

\par The two conditions generated similar numbers of candidate actions but differed substantially in how many actions ultimately entered the meeting. Across the three \textit{With-Pacing} meetings, the system generated 72 candidate actions: 39 were executed individually, 17 were merged into eight interventions, and 16 were canceled because participants had resolved the relevant issue, the content duplicated another action, or the action no longer fit the current discussion. These outcomes produced 47 participant-facing interventions. Across the three \textit{Without-Pacing} meetings, the system generated 78 candidate actions, all of which were executed at a subsequent pause that satisfied the acoustic gate. The difference between conditions therefore arose primarily after candidate generation rather than because \textit{With-Pacing} initially produced fewer candidate support actions.

\par Independent coding of the canceled actions further explains why \textit{With-Pacing} executed fewer interventions. Of its 16 canceled candidate actions, annotators judged that 12 were appropriately canceled at that point, three should have continued waiting, and only one should have been executed immediately. Most often, participants resolved the relevant issue themselves before the next appropriate intervention opportunity arose. These annotations indicate that pacing prevented some actions that were no longer needed from entering the meeting, but also show that cancellation was not always correct and occasionally withheld potentially useful support.

\par The questionnaire and independent annotations further indicate that actions delivered under \textit{With-Pacing} more often fit the discussion at the time they appeared. Participants rated \textit{With-Pacing} higher than \textit{Without-Pacing} on \textbf{Q3} ($M=5.78$ vs.\ $4.56$). Annotators judged 44 of 47 \textit{With-Pacing} interventions to remain relevant at delivery, compared with 64 of 78 \textit{Without-Pacing} interventions. The 14 stale interventions under \textit{Without-Pacing} were typically not factually wrong; rather, participants had resolved the issue while the action was queued, or the subsequent discussion had superseded it. \textbf{F20} recalled a pending action under \textit{With-Pacing} that was never delivered: ``\textit{The agent was shown as waiting, but as we kept talking, we resolved the issue ourselves. It never cut in afterward, and we moved straight on to the next item.}'' Together, the questionnaire, annotations, and interview account suggest that pacing did more than postpone the same action: it kept pending proactive actions revocable.

\par A greater proportion of the interventions delivered under \textit{With-Pacing} were also taken up in subsequent discussion. Participants explicitly responded to or substantively incorporated 35 of 47 \textit{With-Pacing} interventions and 44 of 78 \textit{Without-Pacing} interventions, corresponding to 74\% and 56\%, respectively. Because \textit{With-Pacing} delivered fewer interventions overall, however, the absolute number of acknowledged or adopted interventions was not higher. Participants likewise regarded both conditions as capable of advancing the task, with a slightly higher \textbf{Q7} rating for \textit{With-Pacing} ($M=5.44$ vs.\ $5.11$). These results indicate that actions entering the meeting after continual re-evaluation were more often incorporated into the interaction.

\subsubsection{Acoustic Silence Does Not Mean the Conversation Has Made Room for an Intervention}

\par Participants perceived \textit{With-Pacing} interventions as better aligned with the meeting's rhythm. Ratings for intervention timing and fit with meeting rhythm were higher under \textit{With-Pacing} than under \textit{Without-Pacing} (\textbf{Q1}: $M=5.56$ vs.\ $4.22$; \textbf{Q2}: $M=5.67$ vs.\ $4.11$), while ratings for the negatively worded interruption item \textbf{Q4} were lower ($M=2.67$ vs.\ $4.44$). All three triads showed the same directional pattern on these items. \textbf{Q6} likewise suggests that participants found it easier to continue their original train of thought after an intervention under \textit{With-Pacing} ($M=5.44$ vs.\ $4.44$). However, \textit{With-Pacing} received a lower rating on perceived responsiveness (\textbf{Q5}: $M=4.89$ vs.\ $5.67$), suggesting that its greater selectivity came with a perceived cost to promptness. In the interviews, participants explicitly distinguished between ``no one is speaking'' and ``the discussion has made room for the AI.'' \textbf{F14} explained, ``\textit{The other version jumped in whenever things went quiet, but sometimes I was only pausing to think about what to say next. With-Pacing felt more like it waited until we had actually finished that part.}''

\par The independent annotations likewise showed that \textit{With-Pacing} intervened less often within an unfinished turn. Annotators judged 38 of 47 \textit{With-Pacing} interventions and 47 of 78 \textit{Without-Pacing} interventions to have entered at an appropriate moment, corresponding to 81\% and 60\% of delivered interventions. Five of 47 \textit{With-Pacing} interventions occurred during pauses that contained signs of an unfinished utterance or an imminent continuation, compared with 23 of 78 under \textit{Without-Pacing}. Interactional repairs in which participants had to repeat interrupted content or re-establish their turn occurred 3 and 14 times, respectively. Pacing therefore reduced, but did not eliminate, cases in which the system mistook a within-turn pause for an intervention opportunity: nine \textit{With-Pacing} interventions were still judged mistimed. Because the current pacing mechanism relies primarily on meeting transcripts and voice activity, it remains difficult for the system to reliably recognize pauses in which a participant is searching for words or organizing a thought without producing an explicit linguistic boundary.

\subsubsection{Participants Adjusted Their Speaking Rhythm in Response to Visible Agent States}

\par Participants reported adjusting how they managed the floor in response to visible agent states. Under \textit{With-Pacing}, some participants described leaving a clearer gap after completing their current point when they saw an agent waiting. Under \textit{Without-Pacing}, others described continuing directly into their next utterance to prevent an agent from entering during a brief pause. \textbf{F16} explained, ``\textit{When I saw an agent waiting, I would finish what I was saying and then pause to give it room. In the other version, I would rush into my next sentence because it might jump in as soon as I stopped.}'' Reflecting on this experience, \textbf{F16} added, ``\textit{I liked that. I had a good sense of when to let it take a turn.}'' \textbf{F20} also valued the visible agent states: ``\textit{Being able to see what it was doing made it easier for us to get into a rhythm.}'' These accounts suggest that participants did not simply experience pacing passively; they adjusted their own timing in response to visible agent states. A single session, however, cannot establish whether these adjustments would develop into stable interactional norms over longer-term use.

\section{Discussion}
\subsection{Rethinking AI Participation in Meetings}
\par The dominant paradigm of AI-supported meetings treats AI as an augmentation tool that produces transcripts, summaries, action items, and other informational artifacts at the periphery of the meeting~\cite{chen2025meetmap,asthana2025summaries}. Participants remain responsible for deciding whether and how these artifacts should re-enter the discussion. Proactive meeting agents occupy a different position. By initiating speech or redirecting attention within a shared workspace, an agent places its actions directly into the interaction that participants are already coordinating. Proactive participation is therefore not simply an increase in system capability or autonomy; it redistributes who may initiate action, claim shared attention, and influence the developing course of the meeting~\cite{houtti2025observe,houde2025controlling}.

\par This redistribution creates two related coordination challenges. First, participants must be able to understand what responsibilities an agent assumes, why it is intervening, and what behavior they can reasonably expect from it---requiring heterogeneous support to be organized around stable, recognizable responsibility boundaries. Second, an agent must align its interventions with a rapidly shifting conversation, where an action that initially appears useful may interrupt an ongoing exchange or become obsolete before delivery---requiring candidate actions to be continuously re-evaluated rather than executed immediately upon generation.

\par Our studies clarify how addressing these challenges extends proactive participation beyond earlier frameworks such as \textit{Inner Thoughts}~\cite{liu2025proactive}. First, binding actions to scoped roles and dedicated worksites turned agent identity into both an anticipatory cue and an error boundary---for instance, participants immediately recognized \textit{Tao}'s interventions as progress-related before hearing the full message (\textbf{F2}) and localized distrust to a single agent rather than the whole system after a poor suggestion (\textbf{F10}). Second, because live discussions rapidly resolve or supersede pending issues, \textit{Chorus} explicitly manages the lifecycle of candidate spoken interventions and workspace actions through execution, deferral, merging, and cancellation. For example, \textbf{F20} described seeing an agent wait while participants resolved an issue themselves, after which the proposed intervention was never delivered. Third, exposing lightweight visual cues of runtime states (\textit{listening}, \textit{thinking}, \textit{waiting}, \textit{acting}) shifted intervention timing from unilateral AI scheduling to mutual human--agent coordination, enabling participants to finish a point and deliberately pause to yield the floor (\textbf{F16}). Overall, these insights demonstrate why effective governance of proactive meeting agents requires clearly bounded responsibilities, explicit action lifecycles, and legible runtime cues rather than greater conversational initiative alone.

\subsection{Regulating Proactive AI Actions}

\par When AI shifts from a reactive tool to a proactive participant, \textit{when to act} becomes as important as \textit{what action to take}. In reactive systems, timing is rarely an independent problem because an explicit user request provides both a reason to respond and a natural occasion for doing so. Proactive systems are different: even an action relevant to the current task may disrupt rather than support the discussion if delivered at an inappropriate moment. Our framework addresses this problem by separating the generation of a candidate action from the decision of whether and when that action should enter the interaction. Study 2 provides evidence for the value of this separation: under \textit{With-Pacing}, 72 candidate actions resulted in 47 participant-facing interventions after merging and cancellation, whereas all 78 candidates generated under \textit{Without-Pacing} were eventually executed. Participants perceived \textit{With-Pacing} interventions as better timed, more closely aligned with the meeting's rhythm, and more relevant when delivered. A greater proportion of these interventions was also incorporated into the subsequent discussion. These findings suggest that generating an action should not automatically grant an agent the authority to execute it: planning determines what the agent could do, whereas pacing determines whether a candidate action should receive permission to enter the meeting.

\par Although coding showed that interventions under \textit{With-Pacing} were more often appropriately timed, it also revealed difficulties in identifying when the conversational floor was available: not every silence means that the conversation has made room for a new speaker. Participants distinguished conversational pauses that marked the completion of an utterance or discussion phase from cognitive pauses in which a speaker was still organizing a thought and preparing to continue. According to the coding results, 5 of 47 interventions under \textit{With-Pacing} and 23 of 78 under \textit{Without-Pacing} occurred within an unfinished turn. Overall, nine interventions under \textit{With-Pacing} were still judged mistimed. Although the pacing loop combined LLM-based semantic analysis with voice activity to determine whether an opportunity had emerged, transcript semantics and acoustic silence alone were insufficient to reliably establish whether participants had released the conversational floor. Addressing this limitation may require multimodal perception integrating visual cues, prosodic features, and semantic analysis~\cite{sacks1974simplest,skantze2021turn}.

\par Alongside improving how AI judges when to intervene, meeting systems can help participants create opportunities for agents to act. \textit{Chorus} displays each agent's \textit{listening}, \textit{thinking}, \textit{waiting}, and \textit{acting} states, giving participants cues for adjusting their speaking rhythm. When interviewed in Study 2, \textbf{F16} recalled seeing an agent waiting, finishing his point, and then pausing briefly to give the agent a chance to speak. He appreciated how the visible state helped coordinate turn-taking by giving him a clear cue for when to yield the floor to the agent. Participants can tell at a glance whether an agent is waiting and make room for it by pausing briefly after finishing their point, without operating any interface controls. This example illustrates how a suitable moment for intervention can emerge through mutual adjustment: the agent waits for an opportunity to speak, and participants use its visible waiting state to decide when to yield the floor. This interpretation echoes prior observations that people naturally adjust their behavior when interacting with autonomous agents~\cite{mckee2024warmth,kidd2008robots,takko2021human}. By making agent states visible, \textit{Chorus} provides a starting point for negotiating intervention timing. Future systems could let participants preview pending actions, invite agents to speak, ask them to continue waiting, dismiss proposed actions, or adjust their level of proactivity. Such controls could allow the timing of proactive support to emerge through human--agent coordination rather than unilateral system scheduling.

\subsection{Role Specialization for Legible Agent Participation}
\par Study 1 shifts the question from whether multiple agents are categorically better than a single assistant to how the organization of responsibilities shapes participants' understanding of proactive system behavior. Within our comparison, participants reported that responsibility boundaries and action purposes were clearer under the role-specialized configuration than under the generalist configuration. Participants rated \textit{Chorus} more highly on items concerning responsibility understanding, differentiation among support functions, consistency between actions and responsibilities, and the formation of stable expectations. In interviews, participants described agent identity as a cue to the purpose of an intervention. For example, \textbf{F2} recalled expecting a reminder about time or task progress as soon as \textit{Tao} began speaking, before hearing the full message. This account illustrates how associating an agent with a stable responsibility can help participants interpret why it is intervening. Under the generalist configuration, participants instead had to infer from the content whether the assistant was recording the discussion, managing progress, or offering a suggestion. The primary value of role specialization may therefore lie less in increasing the number of agents or strengthening their social presence than in organizing heterogeneous behaviors into stable and recognizable scopes of responsibility. This finding complements prior work that differentiates agents through roles, expertise, or personas~\cite{quan2025towards,mukhopadhyay2026exploring}: role differentiation can shape not only what agents contribute, but also how users interpret their actions and form expectations about their subsequent behavior.

\par The interviews also suggest that specialized roles can support more localized attribution of responsibility. Under the generalist configuration, some participants became more cautious about other forms of support after the assistant made an error in one function, because every action originated from the same identity. In \textit{Chorus}, by contrast, some participants confined an error and the corresponding adjustment of trust to the agent responsible for that function. From this perspective, a role is more than a capability label or anthropomorphic wrapper. It connects a visible identity with a coordination goal, action scope, and output location, making both system behavior and its failures easier to locate and evaluate.

\par These findings should not be read as establishing a multi-agent architecture as a design requirement. Participants in Study 1 regarded both the multi-agent and single-agent configurations as usable, and the workload measures did not consistently favor either one. Some preferred a single agent for short or routine meetings, whereas others saw value in assigning distinct responsibilities to different agents during more information-dense meetings. Some participants also noted that tracking multiple visible sources could require additional effort when several agents acted in succession. Taken together, these trade-offs point to the need for adaptive representations of responsibility. The broader design objective is not to maximize the number of agents, but to present stable and legible responsibility boundaries at a level of granularity appropriate to the collaborative setting.

\subsection{Limitations and Future Work}
\par Our work has several limitations. First, the two formal studies involved seven triads completing short, role-based planning tasks. These settings do not capture larger, longitudinal, or high-stakes organizational meetings, and participants' single-session experiences cannot establish whether the observed responsibility expectations and timing adaptations would persist over time. Second, Study 1 measured perceived understanding and predictability rather than objective anticipation, shared mental models, or task performance, and its comparison of two complete configurations cannot isolate the effects of visible identities from those of backend organization. Third, neither user study directly measured group collaboration performance or assessed the quality of the groups' final plans, so whether \textit{Chorus} improves team task performance remains an open question. Finally, \textit{Chorus} relies primarily on transcripts, voice activity, meeting metadata, and worksite content, limiting its access to nonverbal cues and making it vulnerable to transcription and model errors. Future work should examine larger groups and authentic longitudinal meetings, isolate the mechanisms evaluated here, incorporate privacy-conscious multimodal sensing, and address factual accuracy, bias, participant control, and organizational governance.

\section{Conclusion}
\par This work examined how to make proactive AI participation in virtual meetings both understandable and appropriately regulated. Building on a formative study, we developed a behavioral framework that defines agent responsibilities through coordination goals and regulates agent actions through \textit{plan-and-pace}. We instantiated the framework in \textit{Chorus} and conducted two studies of responsibility organization and action regulation. In Study 1, participants reported that stable mappings among agent identity, responsibility, and worksite helped them interpret heterogeneous support and attribute errors to specific agents. In Study 2, coding indicated that when agents used \textit{plan-and-pace}, their interventions were more often judged timely and more often judged relevant to the ongoing discussion, and participants reported that agent actions fit the meeting's rhythm better. These findings recast proactive meeting support as a problem of governed participation: agents need not only useful capabilities but also legible responsibility boundaries and context-sensitive permission to exercise them.

\begin{acks}
We gratefully acknowledge the anonymous reviewers for their insightful feedback. This work was supported by the Central Guidance on Local Science and Technology Development Fund of China under Grant No. YDZX20253100001001, the Shanghai Engineering Research Center of Intelligent Vision and Imaging, the Shanghai Frontiers Science Center of Human-centered Artificial Intelligence (ShangHAI), and the MoE Key Laboratory of Intelligent Perception and Human-Machine Collaboration (KLIP-HuMaCo).
\end{acks}

\bibliographystyle{ACM-Reference-Format}
\bibliography{sample-base}

@article{chen2023meetscript,
  title={Meetscript: designing transcript-based interactions to support active participation in group video meetings},
  author={Chen, Xinyue and Li, Shuo and Liu, Shipeng and Fowler, Robin and Wang, Xu},
  journal={Proceedings of the ACM on Human-Computer Interaction},
  volume={7},
  number={CSCW2},
  pages={1--32},
  year={2023},
  publisher={ACM New York, NY, USA}
}

@article{chen2025meetmap,
  title={MeetMap: Real-Time Collaborative Dialogue Mapping with LLMs in Online Meetings},
  author={Chen, Xinyue and Yap, Nathan and Lu, Xinyi and Gunal, Aylin and Wang, Xu},
  journal={Proceedings of the ACM on Human-Computer Interaction},
  volume={9},
  number={2},
  pages={1--35},
  year={2025},
  publisher={ACM New York, NY, USA}
}

@inproceedings{chen2025we,
  title={Are We On Track? AI-Assisted Active and Passive Goal Reflection During Meetings},
  author={Chen, Xinyue and Tankelevitch, Lev and Vanukuru, Rishi and Scott, Ava Elizabeth and Panda, Payod and Rintel, Sean},
  booktitle={Proceedings of the 2025 CHI Conference on Human Factors in Computing Systems},
  pages={1--22},
  year={2025}
}

@article{chen2025more,
  title={More ai assistance reduces cognitive engagement: Examining the ai assistance dilemma in ai-supported note-taking},
  author={Chen, Xinyue and Ruan, Kunlin and Ju, Kexin Phyllis and Yap, Nathan and Wang, Xu},
  journal={Proceedings of the ACM on Human-Computer Interaction},
  volume={9},
  number={7},
  pages={1--29},
  year={2025},
  publisher={ACM New York, NY, USA}
}

@inproceedings{xia2023crosstalk,
  title={CrossTalk: Intelligent substrates for language-oriented interaction in video-based communication and collaboration},
  author={Xia, Haijun and Wang, Tony and Gunturu, Aditya and Jiang, Peiling and Duan, William and Yao, Xiaoshuo},
  booktitle={Proceedings of the 36th Annual ACM Symposium on User Interface Software and Technology},
  pages={1--16},
  year={2023}
}

@inproceedings{liu2023visual,
  title={Visual captions: augmenting verbal communication with on-the-fly visuals},
  author={Liu, Xingyu" Bruce" and Kirilyuk, Vladimir and Yuan, Xiuxiu and Olwal, Alex and Chi, Peggy and Chen, Xiang" Anthony" and Du, Ruofei},
  booktitle={Proceedings of the 2023 CHI Conference on Human Factors in Computing Systems},
  pages={1--20},
  year={2023}
}

@inproceedings{houtti2025observe,
  title={Observe, Ask, Intervene: Designing AI Agents for More Inclusive Meetings},
  author={Houtti, Mo and Zhou, Moyan and Terveen, Loren and Chancellor, Stevie},
  booktitle={Proceedings of the 2025 CHI Conference on Human Factors in Computing Systems},
  pages={1--18},
  year={2025},
  doi={10.1145/3706598.3713838}
}

@inproceedings{park2024coexplorer,
  title={The CoExplorer Technology probe: A generative AI-powered adaptive interface to support intentionality in planning and running video meetings},
  author={Park, Gun Woo and Panda, Payod and Tankelevitch, Lev and Rintel, Sean},
  booktitle={Proceedings of the 2024 ACM Designing Interactive Systems Conference},
  pages={1638--1657},
  year={2024},
  doi={10.1145/3643834.3661507}
}

@inproceedings{liu2025proactive,
  title={Proactive Conversational Agents with Inner Thoughts},
  author={Liu, Xingyu Bruce and Fang, Shitao and Shi, Weiyan and Wu, Chien-Sheng and Igarashi, Takeo and Chen, Xiang Anthony},
  booktitle={Proceedings of the 2025 CHI Conference on Human Factors in Computing Systems},
  pages={1--19},
  year={2025},
  doi={10.1145/3706598.3713760}
}

@inproceedings{chen2025needhelp,
  title={Need Help? Designing Proactive {AI} Assistants for Programming},
  author={Chen, Valerie and Zhu, Alan and Zhao, Sebastian and Mozannar, Hussein and Sontag, David and Talwalkar, Ameet},
  booktitle={Proceedings of the 2025 CHI Conference on Human Factors in Computing Systems},
  pages={1--18},
  year={2025},
  doi={10.1145/3706598.3714002}
}

@inproceedings{mukhopadhyay2026exploring,
  title={Exploring The Impact of Proactive Generative AI Agent Roles In Time-Sensitive Collaborative Problem-Solving Tasks},
  author={Mukhopadhyay, Anirban and Salubre, Kevin and Javed, Hifza and Mehrotra, Shashank and Akash, Kumar},
  booktitle={Proceedings of the 2026 CHI Conference on Human Factors in Computing Systems},
  pages={1--26},
  year={2026},
  doi={10.1145/3772318.3791592}
}

@inproceedings{chen2025balanced,
  title={Maintaining ``Balanced'' Conflict: Proactive Intervention Strategies of {AI} Voice Agents in Online Collaboration of Temporary Design Teams},
  author={Chen, XinHui and Yuan, Xiang and Zhang, Hui and Zheng, Ruixiao and Wei, Wanyi},
  booktitle={Proceedings of the 2025 CHI Conference on Human Factors in Computing Systems},
  pages={1--19},
  year={2025},
  doi={10.1145/3706598.3713457}
}

@article{johnson2025synchronous,
  title={Exploring Collaborative {GenAI} Agents in Synchronous Group Settings: Eliciting Team Perceptions and Design Considerations for the Future of Work},
  author={Johnson, Janet G. and Peralta, Macarena and Kaur, Mansanjam and Huang, Ruijie Sophia and Zhao, Sheng and Guan, Ruijian Hannah and Rajaram, Shwetha and Nebeling, Michael},
  journal={Proceedings of the ACM on Human-Computer Interaction},
  volume={9},
  number={7},
  pages={1--33},
  year={2025},
  doi={10.1145/3757595}
}

@inproceedings{lee2025catalysts,
  title={Conversational Agents as Catalysts for Critical Thinking: Challenging Social Influence in Group Decision-Making},
  author={Lee, Soohwan and Hwang, Seoyeong and Kim, Dajung and Lee, Kyungho},
  booktitle={Extended Abstracts of the 2025 CHI Conference on Human Factors in Computing Systems},
  pages={1--12},
  year={2025},
  doi={10.1145/3706599.3719792}
}

@inproceedings{chandrasegaran2019talktraces,
  title={TalkTraces: Real-time capture and visualization of verbal content in meetings},
  author={Chandrasegaran, Senthil and Bryan, Chris and Shidara, Hidekazu and Chuang, Tung-Yen and Ma, Kwan-Liu},
  booktitle={Proceedings of the 2019 CHI conference on human factors in computing systems},
  pages={1--14},
  year={2019}
}

@misc{microsoft_copilot,
  author={Microsoft},
  title={Use Copilot in Microsoft Teams meetings},
  url={https://support.microsoft.com/en-us/office/use-copilot-in-microsoft-teams-meetings-0bf9dd3c-96f7-44e2-8bb8-790bedf066b1},
  year={2026}
}

@misc{microsoft_facilitator,
  author={Microsoft},
  title={Facilitator in Microsoft Teams meetings},
  url={https://support.microsoft.com/en-us/office/facilitator-in-microsoft-teams-meetings-37657f91-39b5-40eb-9421-45141e3ce9f6},
  year={2026}
}

@misc{zoom_ai,
  author={Zoom},
  title={Zoom's smart AI assistant that empowers you},
  url={https://www.zoom.com/en/products/ai-assistant/},
  year={2026}
}

@article{seeber2020machines,
  title={Machines as teammates: A research agenda on AI in team collaboration},
  author={Seeber, Isabella and Bittner, Eva and Briggs, Robert O and De Vreede, Triparna and De Vreede, Gert-Jan and Elkins, Aaron and Maier, Ronald and Merz, Alexander B and Oeste-Rei{\ss}, Sarah and Randrup, Nils and others},
  journal={Information \& management},
  volume={57},
  number={2},
  pages={103174},
  year={2020},
  publisher={Elsevier}
}

@article{andrews2023role,
  title={The role of shared mental models in human-AI teams: a theoretical review},
  author={Andrews, Robert W and Lilly, J Mason and Srivastava, Divya and Feigh, Karen M},
  journal={Theoretical Issues in Ergonomics Science},
  volume={24},
  number={2},
  pages={129--175},
  year={2023},
  publisher={Taylor \& Francis}
}

@article{clark1991grounding,
  title={Grounding in communication.},
  author={Clark, Herbert H and Brennan, Susan E},
  year={1991},
  publisher={American Psychological Association}
}

@inproceedings{dourish1992awareness,
  title={Awareness and coordination in shared workspaces},
  author={Dourish, Paul and Bellotti, Victoria},
  booktitle={Proceedings of the 1992 ACM conference on Computer-supported cooperative work},
  pages={107--114},
  year={1992}
}

@inproceedings{hindus1992ubiquitous,
  title={Ubiquitous audio: capturing spontaneous collaboration},
  author={Hindus, Debby and Schmandt, Chris},
  booktitle={Proceedings of the 1992 ACM conference on Computer-supported cooperative work},
  pages={210--217},
  year={1992}
}

@inproceedings{renals2007recognition,
  title={Recognition and understanding of meetings the AMI and AMIDA projects},
  author={Renals, Steve and Hain, Thomas and Bourlard, Herv{\'e}},
  booktitle={2007 IEEE Workshop on Automatic Speech Recognition \& Understanding (ASRU)},
  pages={238--247},
  year={2007},
  organization={IEEE}
}

@inproceedings{samrose2021meetingcoach,
  title={Meetingcoach: An intelligent dashboard for supporting effective \& inclusive meetings},
  author={Samrose, Samiha and McDuff, Daniel and Sim, Robert and Suh, Jina and Rowan, Kael and Hernandez, Javier and Rintel, Sean and Moynihan, Kevin and Czerwinski, Mary},
  booktitle={Proceedings of the 2021 CHI conference on human factors in computing systems},
  pages={1--13},
  year={2021}
}

@inproceedings{dahlback1993wizard,
  title={Wizard of Oz studies: why and how},
  author={Dahlb{\"a}ck, Nils and J{\"o}nsson, Arne and Ahrenberg, Lars},
  booktitle={Proceedings of the 1st international conference on Intelligent user interfaces},
  pages={193--200},
  year={1993}
}

@inproceedings{maulsby1993prototyping,
  title={Prototyping an intelligent agent through Wizard of Oz},
  author={Maulsby, David and Greenberg, Saul and Mander, Richard},
  booktitle={Proceedings of the INTERACT'93 and CHI'93 conference on Human factors in computing systems},
  pages={277--284},
  year={1993}
}

@article{clarke2017thematic,
  title={Thematic analysis},
  author={Clarke, Victoria and Braun, Virginia},
  journal={The journal of positive psychology},
  volume={12},
  number={3},
  pages={297--298},
  year={2017},
  publisher={Taylor \& Francis}
}

@article{asthana2025summaries,
  title={Summaries, Highlights, and Action items: Design, implementation and evaluation of an LLM-powered meeting recap system},
  author={Asthana, Sumit and Hilleli, Sagi and He, Pengcheng and Halfaker, Aaron},
  journal={Proceedings of the ACM on Human-Computer Interaction},
  volume={9},
  number={2},
  pages={1--29},
  year={2025},
  publisher={ACM New York, NY, USA}
}

@article{morrison2024ai,
  title={AI-powered reminders for collaborative tasks: experiences and futures},
  author={Morrison, Katelyn and Iqbal, Shamsi T and Horvitz, Eric},
  journal={Proceedings of the ACM on Human-Computer Interaction},
  volume={8},
  number={CSCW1},
  pages={1--20},
  year={2024},
  publisher={ACM New York, NY, USA}
}

@inproceedings{bicharra2004cutting,
  title={Cutting to the chase: improving meeting effectiveness by focusing on the agenda},
  author={Bicharra Garcia, Ana Cristina and Kunz, John and Fischer, Martin},
  booktitle={Proceedings of the 2004 ACM conference on Computer supported cooperative work},
  pages={346--349},
  year={2004}
}

@inproceedings{shaer2024ai,
  title={AI-Augmented Brainwriting: Investigating the use of LLMs in group ideation},
  author={Shaer, Orit and Cooper, Angelora and Mokryn, Osnat and Kun, Andrew L and Ben Shoshan, Hagit},
  booktitle={Proceedings of the 2024 CHI Conference on Human Factors in Computing Systems},
  pages={1--17},
  year={2024}
}

@inproceedings{houde2025controlling,
  title={Controlling AI Agent Participation in Group Conversations: A Human-Centered Approach},
  author={Houde, Stephanie and Brimijoin, Kristina and Muller, Michael and Ross, Steven I and Silva Moran, Dario Andres and Gonzalez, Gabriel Enrique and Kunde, Siya and Foreman, Morgan A and Weisz, Justin D},
  booktitle={Proceedings of the 30th International Conference on Intelligent User Interfaces},
  pages={390--408},
  year={2025},
  doi={10.1145/3708359.3712089}
}

@inproceedings{bouschery2023ai,
  title={AI-Augmented Creativity: Overcoming the Productivity Loss in Brainstorming Groups},
  author={Bouschery, Sebastian Gregor and Blazevic, Vera and Piller, Frank T},
  booktitle={Academy of Management Proceedings},
  volume={2023},
  number={1},
  pages={11938},
  year={2023},
  organization={Academy of Management Briarcliff Manor, NY 10510}
}

@article{ju2025collaborating,
  title={Collaborating with ai agents: Field experiments on teamwork, productivity, and performance},
  author={Ju, Harang and Aral, Sinan},
  journal={arXiv preprint arXiv:2503.18238},
  year={2025}
}

@inproceedings{chiang2024enhancing,
  title={Enhancing ai-assisted group decision making through llm-powered devil's advocate},
  author={Chiang, Chun-Wei and Lu, Zhuoran and Li, Zhuoyan and Yin, Ming},
  booktitle={Proceedings of the 29th International Conference on Intelligent User Interfaces},
  pages={103--119},
  year={2024}
}

@inproceedings{quan2025towards,
  title={Towards AI as Colleagues: Multi-Agent System Improves Structured Ideation Processes},
  author={Quan, Kexin and Albassam, Dina and Wu, Mengke and Ding, Zijian and Chin, Jessie},
  booktitle={Proceedings of the 2026 CHI Conference on Human Factors in Computing Systems},
  year={2026},
  doi={10.1145/3772318.3790375}
}

@article{a2014understanding,
  title={Understanding workplace meetings: A qualitative taxonomy of meeting purposes},
  author={A. Allen, Joseph and Beck, Tammy and W. Scott, Cliff and G. Rogelberg, Steven},
  journal={Management Research Review},
  volume={37},
  number={9},
  pages={791--814},
  year={2014},
  publisher={Emerald Group Publishing Limited}
}

@inproceedings{allen2001architecture,
  title={An architecture for more realistic conversational systems},
  author={Allen, James and Ferguson, George and Stent, Amanda},
  booktitle={Proceedings of the 6th international conference on Intelligent user interfaces},
  pages={1--8},
  year={2001}
}

@inproceedings{horvitz1999principles,
  title={Principles of mixed-initiative user interfaces},
  author={Horvitz, Eric},
  booktitle={Proceedings of the SIGCHI conference on Human Factors in Computing Systems},
  pages={159--166},
  year={1999}
}

@article{horvitz2007reflections,
  title={Reflections on challenges and promises of mixed-initiative interaction},
  author={Horvitz, Eric J},
  journal={AI Magazine},
  volume={28},
  number={2},
  pages={3--3},
  year={2007}
}

@article{cabrera2023improving,
  title={Improving human-AI collaboration with descriptions of AI behavior},
  author={Cabrera, {\'A}ngel Alexander and Perer, Adam and Hong, Jason I},
  journal={Proceedings of the ACM on Human-Computer Interaction},
  volume={7},
  number={CSCW1},
  pages={1--21},
  year={2023},
  publisher={ACM New York, NY, USA}
}

@inproceedings{pongolini2011global,
  title={Global online meetings in virtual teams: from media choice to interaction negotiation},
  author={Pongolini, Malin and Lundin, Johan and Svensson, Lars},
  booktitle={Proceedings of the 5th International Conference on Communities and Technologies},
  pages={108--117},
  year={2011}
}

@inproceedings{sarkar2021promise,
  title={The promise and peril of parallel chat in video meetings for work},
  author={Sarkar, Advait and Rintel, Sean and Borowiec, Damian and Bergmann, Rachel and Gillett, Sharon and Bragg, Danielle and Baym, Nancy and Sellen, Abigail},
  booktitle={Extended abstracts of the 2021 CHI conference on human factors in computing systems},
  pages={1--8},
  year={2021}
}

@inproceedings{mcgregor2017more,
  title={More to meetings: challenges in using speech-based technology to support meetings},
  author={McGregor, Moira and Tang, John C},
  booktitle={Proceedings of the 2017 ACM conference on computer supported cooperative work and social computing},
  pages={2208--2220},
  year={2017}
}

@inproceedings{son2023okay,
  title={It is okay to be distracted: how real-time transcriptions facilitate online meeting with distraction},
  author={Son, Seoyun and Choi, Junyoug and Lee, Sunjae and Song, Jean Y and Shin, Insik},
  booktitle={Proceedings of the 2023 CHI conference on human factors in computing systems},
  pages={1--19},
  year={2023}
}

@inproceedings{lee2025since,
  title={Since u been gone: Augmenting context-aware transcriptions for re-engaging in immersive vr meetings},
  author={Lee, Geonsun and Yang, Yue and Healey, Jennifer and Manocha, Dinesh},
  booktitle={Proceedings of the 2025 CHI Conference on Human Factors in Computing Systems},
  pages={1--20},
  year={2025}
}

@inproceedings{orebaek2020beacon,
  title={BEACON: A CSCW tool for enhancing co-located meetings through temporal and activity awareness},
  author={{\O}reb{\ae}k, Ole-Edvard and Aarlien, David and Said, Fahad Faisal and Andreassen, Karoline and Carcani, Klaudia},
  booktitle={ACHI’20: Proceedings of the Thirteenth International Conference on Advances in Computer-Human Interactions},
  year={2020}
}

@article{mckee2024warmth,
  title={Warmth and competence in human-agent cooperation},
  author={McKee, Kevin R and Bai, Xuechunzi and Fiske, Susan T},
  journal={Autonomous Agents and Multi-Agent Systems},
  volume={38},
  number={1},
  pages={23},
  year={2024},
  publisher={Springer}
}

@inproceedings{kidd2008robots,
  title={Robots at home: Understanding long-term human-robot interaction},
  author={Kidd, Cory D and Breazeal, Cynthia},
  booktitle={2008 IEEE/RSJ International Conference on Intelligent Robots and Systems},
  pages={3230--3235},
  year={2008},
  organization={IEEE}
}

@article{takko2021human,
  title={Human-agent coordination in a group formation game},
  author={Takko, Tuomas and Bhattacharya, Kunal and Monsivais, Daniel and Kaski, Kimmo},
  journal={Scientific Reports},
  volume={11},
  number={1},
  pages={10744},
  year={2021},
  publisher={Nature Publishing Group UK London}
}

@article{sacks1974simplest,
  title={A Simplest Systematics for the Organization of Turn-Taking for Conversation},
  author={Sacks, Harvey and Schegloff, Emanuel A. and Jefferson, Gail},
  journal={Language},
  volume={50},
  number={4},
  pages={696--735},
  year={1974},
  doi={10.1353/lan.1974.0010}
}

@article{skantze2021turn,
  title={Turn-Taking in Conversational Systems and Human--Robot Interaction: A Review},
  author={Skantze, Gabriel},
  journal={Computer Speech \& Language},
  volume={67},
  pages={101178},
  year={2021},
  doi={10.1016/j.csl.2020.101178}
}

@article{mcfarlane2002scope,
  title={The Scope and Importance of Human Interruption in Human--Computer Interaction Design},
  author={McFarlane, Daniel C. and Latorella, Kara A.},
  journal={Human--Computer Interaction},
  volume={17},
  number={1},
  pages={1--61},
  year={2002},
  doi={10.1207/S15327051HCI1701_1}
}

@article{bailey2006need,
  title={On the Need for Attention-Aware Systems: Measuring Effects of Interruption on Task Performance, Error Rate, and Affective State},
  author={Bailey, Brian P. and Konstan, Joseph A.},
  journal={Computers in Human Behavior},
  volume={22},
  number={4},
  pages={685--708},
  year={2006},
  doi={10.1016/j.chb.2005.12.009}
}

@article{edmondson1999psychological,
  title={Psychological Safety and Learning Behavior in Work Teams},
  author={Edmondson, Amy},
  journal={Administrative Science Quarterly},
  volume={44},
  number={2},
  pages={350--383},
  year={1999},
  doi={10.2307/2666999}
}

@incollection{meinecke2015social,
  title={Social Dynamics at Work: Meetings as a Gateway},
  author={Meinecke, Annika L. and Lehmann-Willenbrock, Nale},
  booktitle={The Cambridge Handbook of Meeting Science},
  editor={Allen, Joseph A. and Lehmann-Willenbrock, Nale and Rogelberg, Steven G.},
  pages={325--356},
  year={2015},
  publisher={Cambridge University Press}
}

@article{schneider2018positive,
  title={Positive Affect through Interactions in Meetings: The Role of Proactive and Supportive Statements},
  author={Schneider, Kurt and Kl{\"u}nder, Jil and Kortum, Fabian and Handke, Lisa and Straube, Julia and Kauffeld, Simone},
  journal={Journal of Systems and Software},
  volume={143},
  pages={59--70},
  year={2018},
  doi={10.1016/j.jss.2018.05.001}
}

@article{bai2025can,
  title={I Can't Join, but I Will Send My Agent: Stand-in Enhanced Asynchronous Meetings (SEAM)},
  author={Bai, Zhongyi and Gr{\o}nb{\ae}k, Jens Emil Sloth and Irlitti, Andrew and Knibbe, Jarrod and Velloso, Eduardo},
  journal={Proceedings of the ACM on Interactive, Mobile, Wearable and Ubiquitous Technologies},
  volume={9},
  number={4},
  pages={1--39},
  year={2025},
  publisher={ACM, New York, NY, USA}
}

\appendix

\newpage
\section{Wizard-of-Oz Intervention Protocol}
\label{app:woz-protocol}

\par The \textbf{Wizard Panel} facilitated the intervention workflow depicted in \autoref{fig:woz-setup}. The Wizard continuously monitored the meeting context---including video, audio, and chat---within \textit{Microsoft Teams} (\autoref{fig:woz-setup}~A). Drawing on four intervention rules derived from prior work on meeting support (\autoref{fig:woz-setup}~B), the Wizard assessed whether the ongoing discussion presented an appropriate opportunity for a summary, progress reminder, reflective question, or participation-regulation action. To promote consistency across sessions, the Wizard logged a candidate action only upon observing the corresponding cue specified in \autoref{tab:woz-rules}, and verified that the action's content remained relevant to the current conversation before delivering it. When additional context was needed, the Wizard queried \textit{Copilot}~\cite{microsoft_copilot} to obtain a quick summary or retrieve earlier discussion content (\autoref{fig:woz-setup}~C). While \textit{Copilot}'s responses informed the Wizard's situational awareness, they did not automatically trigger or generate the final intervention; instead, the Wizard retained full control over whether to act, when to intervene, and how to phrase the action. Once an intervention was confirmed, the Wizard delivered it through the AI assistant's synthesized voice or chat interface (\autoref{fig:woz-setup}~D). In general, time reminders, reflective questions, and invitations to participate---which required the group's immediate collective attention---were delivered via voice, whereas summaries and non-urgent information that participants might need to revisit were provided through chat.

\begin{table}[hb]
    \caption{Wizard-of-Oz intervention rules.}
    \label{tab:woz-rules}
    \Description{The table maps four Wizard intervention types to observed meeting cues and example actions. Discussion summaries respond to topic transitions, progress reminders address stalled progress or time pressure, reflective questions prompt participants to examine insufficiently explored ideas, and participation regulation invites contributions from members who have had limited opportunities to speak.}
    \footnotesize
    \setlength{\tabcolsep}{3pt}
    \setlength{\questionWidth}{\dimexpr(\linewidth-0.22\linewidth-4\tabcolsep)/2\relax}
    \begin{tabular}{@{}p{0.22\linewidth}p{\questionWidth}p{\questionWidth}@{}}
        \toprule
        \raggedright \textbf{Intervention Type} & \raggedright \textbf{Observed Cue} & \raggedright \textbf{Example Action} \tabularnewline
        \midrule
        \raggedright Discussion Summary & \raggedright A topic was nearing completion, or the group was preparing to move to another topic. & \raggedright Summarize ideas, decisions, and unresolved questions raised so far~\cite{asthana2025summaries,chen2025more}. \tabularnewline
        \midrule
        \raggedright Progress Reminder & \raggedright The discussion had drifted from its goal, progress had stalled, or little time remained. & \raggedright Remind the group of the meeting goal, next step, or remaining time~\cite{morrison2024ai}. \tabularnewline
        \midrule
        \raggedright Reflective Question & \raggedright An idea had been raised, but its rationale, implications, or alternatives had not been explored. & \raggedright Ask participants to clarify an idea or compare alternatives~\cite{samrose2021meetingcoach,chen2025we}. \tabularnewline
        \midrule
        \raggedright Participation Regulation & \raggedright One member had dominated the discussion, or another had gone without an opportunity to speak for an extended period. & \raggedright Invite a member who had not yet fully expressed their view to contribute~\cite{houtti2025observe}. \tabularnewline
        \bottomrule
    \end{tabular}
\end{table}

\newpage
\section{Plan-and-Pace Algorithm}

\begin{algorithm}[hb]
\caption{Plan-and-pace mechanism for the agent.}
\label{alg:plan-and-pace}
\KwIn{Coordination Goal $G$, Action Space $A$}
\KwData{Waiting Set $W\leftarrow \emptyset$}
\BlankLine
\tcp{Loop 1: Planning (WHAT to propose)}
\While{the agent is active}{
    $P_t \leftarrow \text{ObserveMeetingState}(G)$\;
    $A'_t \leftarrow \text{PlanActions}(G,P_t,A)$\;
    $W \leftarrow W \cup A'_t$\;
}
\BlankLine
\tcp{Loop 2: Pacing (WHETHER AND WHEN to act)}
\While{the agent is active}{
    $\widehat{W}_t \leftarrow \text{Snapshot}(W)$\;
    \If{$\widehat{W}_t \neq \emptyset$}{
        $P_t \leftarrow \text{ObserveMeetingState}(G)$\;
        $D_t \leftarrow \text{PaceActions}(G,P_t,\widehat{W}_t)$\;
        \ForEach{tagged disposition $d \in D_t$}{
            \Switch{$d$}{
                \Case{$\text{Execute}(a)$}{
                    $\text{Execute}(a)$\;
                    $W \leftarrow W \setminus \{a\}$\;
                }
                \Case{$\text{Defer}(a)$}{
                    \tcp{Retain $a$ in $W$}
                }
                \Case{$\text{Drop}(a)$}{
                    $W \leftarrow W \setminus \{a\}$\;
                }
                \Case{$\text{Merge}(S,a^*)$}{
                    $W \leftarrow (W \setminus S) \cup \{a^*\}$\;
                    \tcp{$S\subseteq\widehat{W}_t$, $|S|\geq2$, $a^*\in A$}
                }
            }
        }
    }
}
\end{algorithm}
\end{document}